\documentclass[preprint, superscriptaddress,amsmath, nofootinbib]{revtex4-1}
\pdfoutput=1
\usepackage{array}[=2016-10-06]
\usepackage{dcolumn}% Align table columns on decimal point
\usepackage{bm}% bold math
\usepackage{graphicx}% Include figure files
\usepackage{tikz}
\usepackage{rotating}
\usepackage{amssymb,amsmath}
\usepackage{multirow}
\usepackage{units,changes}
\usepackage{color,url}
\usepackage{tabu}
\usepackage[colorlinks=true,urlcolor=blue,anchorcolor=blue
,citecolor=blue,filecolor=blue,linkcolor=blue,menucolor=blue
,linktocpage=true,pdfproducer=medialab,pdfa=true]{hyperref}
\usepackage{colordvi}
\usepackage{subcaption}
\def\beqa{\begin{eqnarray}}
\def\eeqa{\end{eqnarray}}

\usepackage{soul}
\usepackage{slashed}
\usepackage{booktabs}
\usepackage{stackengine}
\usetikzlibrary{arrows.meta,positioning,calc,backgrounds}
\usepackage{etoolbox}
\usepackage{adjustbox}
\AtBeginEnvironment{table}{\linespread{1.5}\selectfont}
\begin{document}

%\preprint{CPTNP-2026-xxx}

\title{Detecting long-lived hidden vector mesons at Belle II and in its far detectors}
\def\slash#1{#1\!\!\!/}

\author{Wenbin Huang}
\email{251002039@njnu.edu.cn}
\affiliation{Department of Physics and Institute of Theoretical Physics, Nanjing Normal University, Nanjing, 210023, P. R. China}

\author{Chih-Ting Lu}
\email{ctlu@njnu.edu.cn}
\affiliation{Department of Physics and Institute of Theoretical Physics, Nanjing Normal University, Nanjing, 210023, P. R. China}
\affiliation{Nanjing Key Laboratory of Particle Physics and Astrophysics, Nanjing, 210023, China}

\begin{abstract}

QCD-like hidden sectors with a dark photon portal host composite DM and long-lived particle candidates. We consider two scenarios: hidden pion DM ($m_{A'}/m_{\pi_D} > 2$) and composite asymmetric DM ($m_{\pi_D}/m_{A'} < 2$), whose DM candidate is the lightest hidden baryon. Although both models have been explored, their long-lived hidden vector meson, $V_D$, signatures at Belle II and in its proposed far detectors, GAZELLE, have not yet been studied in a dedicated way. In this work, we study the mass spectrum, the two-body ($V_D^0\to\ell^+\ell^-$) and three-body ($V_D^\pm\to\pi_D^\pm\ell^+\ell^-$) hidden vector meson decays, and apply the trigger and event selection analysis at Belle II, as well as estimate the detectability at GAZELLE. In the hidden pion DM scenario, the on-shell $A'\to V_D\pi_D$ gives one long-lived $V_D$ per event. Both the two-body-plus-three-body and the two-body-only $V_D$ decays are considered, the former widening the reach, and Belle II and GAZELLE reach the limit of the kinematic mixing parameter $\epsilon\simeq1.1\times10^{-4}$ and $\epsilon\simeq2\times10^{-5}-2\times10^{-4}$ at $m_{A'}=1$ GeV, respectively. In the composite asymmetric DM scenario, the hidden quark pair is first produced from an off-shell $A'$ and then undergoes dark shower and hadronization, yielding several stable $\pi_D$'s and long-lived $V_D$'s, so that the multiplicity of $V_D$ decay vertices serves as the observable. The reach is bounded at both ends. Belle II reaches $\epsilon\simeq 4.7\times10^{-4}-1.2\times10^{-3}$, while GAZELLE reaches $\epsilon\simeq 3\times10^{-5}-4\times10^{-2}$ at $m_{A'}=0.3$ GeV. Both lie beyond the existing bounds and are complementary, and most of the reach lies where the QCD-like hidden sector reproduces the observed DM abundance.

\end{abstract}

\maketitle

\section{Introduction}

Although there is solid astrophysical and cosmological evidence supporting the existence of dark matter (DM), we still know very little about its properties~\cite{Bertone:2004pz,Arbey:2021gdg,Cirelli:2024ssz}. The mass of DM and its interaction strength with Standard Model (SM) particles can span several orders of magnitude, making the detection of DM challenging~\cite{Cirelli:2024ssz,Battaglieri:2017aum}. Among various DM candidates, weakly interacting massive particles (WIMPs) have received special attention in the past because their predicted mass lies around the electroweak scale and their coupling strength is close to that of weak interactions~\cite{Arcadi:2017kky,Arcadi:2024ukq}. Consequently, dedicated direct detection~\cite{Schumann:2019eaa}, indirect detection~\cite{Gaskins:2016cha}, and collider searches~\cite{Kahlhoefer:2017dnp,Boveia:2018yeb} have been developed to capture WIMPs. However, there is still no concrete evidence to support this class of DM models. As a result, researchers have extended their focus beyond WIMPs.

Sub‑GeV DM candidates are a natural extension of WIMPs, featuring a lighter mass range and weaker coupling strength to SM particles~\cite{Knapen:2017xzo,Lin:2019uvt}. To evade the Lee‑Weinberg bound~\cite{Lee:1977ua}, a light mediator is often introduced in this class of DM models. Therefore, in addition to searching for the DM particle itself, the exploration of light mediators also constitutes an important direction~\cite{Darme:2017glc,Fabbrichesi:2020wbt,Bharucha:2022lty}. Moreover, the hidden sector can be as rich in particle content as our visible sector, rather than containing only a single DM candidate~~\cite{Cirelli:2024ssz,Battaglieri:2017aum,Asadi:2026mip}. In particular, a hidden sector with a non‑Abelian gauge symmetry that behaves like QCD is an interesting proposal~\cite{Blinnikov:1982eh,Blinnikov:1983gh,Khlopov:1989fj,Strassler:2006im,Alves:2009nf,SpierMoreiraAlves:2010err,Bai:2013xga,Hochberg:2014kqa}. First, the DM candidate becomes a composite particle (a hidden hadron) instead of a fundamental particle~\cite{Kribs:2016cew}. Second, the stronger self‑interactions among these hidden particles naturally make the DM candidate a strongly interacting massive particle (SIMP)~\cite{Hochberg:2014kqa}, which possesses non‑negligible self‑interactions that can help resolve small‑scale structure puzzles~\cite{Tulin:2017ara}. Finally, the abundance of hidden bound states in this type of DM model offers rich opportunities for phenomenological studies~\cite{Hochberg:2015vrg,Berlin:2018tvf,Choi:2018iit,Katz:2020ywn,Kamada:2021cow,Kuwahara:2023vfc,Bernreuther:2023kcg,Bernreuther:2025xqk,HPS:2025jcu,Chen:2026oku,Cheng:2026bqf,Cruz:2026dwa,Lu:2026kdm}. 

In addition, the matter‑antimatter asymmetry in our Universe is another compelling puzzle calling for new physics beyond the SM~\cite{Sakharov:1967dj,Dine:2003ax}. Moreover, the observed abundance ratio of DM to baryons in our Universe is about five, which also prompts us to consider the origin of the coincidence problem. The asymmetric dark matter (ADM) framework provides an elegant approach to simultaneously address both of these issues~\cite{Petraki:2013wwa,Zurek:2013wia}. A QCD‑like hidden sector can again naturally fit into the ADM framework~\cite{Blinnikov:1982eh,Blinnikov:1983gh,Khlopov:1989fj,Bai:2013xga,Lonsdale:2017mzg,Ibe:2018juk,Ibe:2018tex,Ibe:2019ena,Hall:2019rld,Zhang:2021orr,Bottaro:2021aal,Ibe:2021gil,Ritter:2022opo}. The lightest hidden baryon (analogous to the proton in the visible sector) becomes a viable DM candidate and easily evades cosmological constraints and indirect detection bounds because of the absence of pair annihilation in the late Universe.\footnote{With specific model building, novel pair annihilation via oscillating composite ADM~\cite{Ibe:2019yra} or ADM decay in the present Universe remains possible for indirect detection~\cite{Das:2024tmx}.} In this context, direct detection and collider searches become important probes for exploring composite ADM models~\cite{Schwaller:2015gea,Renner:2018fhh,Zhang:2021orr,Kamada:2021cow,Kuwahara:2023vfc,Lu:2025cty}. 

In this work, we focus on QCD-like hidden sectors with a dark photon portal~\cite{Berlin:2018tvf,Ibe:2018juk,Kuwahara:2023vfc} as the framework. We study two scenarios separately. Scenario~1 is based on the SIMP scenario, with hidden pions as DM candidates~\cite{Berlin:2018tvf}. Scenario~2 is instead based on the ADM scenario, with the lightest hidden baryon as the DM candidate~\cite{Ibe:2018juk,Kuwahara:2023vfc}. The hidden pions are stable or very long-lived, whereas the hidden vector mesons naturally behave as long-lived particles (LLPs). Therefore, to search for long-lived hidden vector mesons in collider experiments, we focus on displaced-vertex (DV) searches at Belle II~\cite{Bernreuther:2022jlj,Lu:2025cty} and searches for LLPs in the proposed Belle II far detectors, GAZELLE and GODZILLA~\cite{Dreyer:2021aqd}. The long-lived hidden vector mesons are produced through on-shell \(A'\) decays, so a typical single-DV signature appears in Scenario~1. In contrast, multiple dark mesons can be generated through dark shower and hadronization processes initiated by an off-shell \(A'\). Consequently, more than one DV can be detected in Scenario~2. In addition, we study the mono-photon signature at Belle II as a complementary search, to account for surviving hidden pions and vector mesons that escape the main detector in Scenario~1. 

The rest of this paper is organized as follows. The theoretical framework of QCD-like hidden sectors and the two benchmark models are reviewed in Sec.~\ref{sec:models}. The search strategies and kinematic distributions for the DV and mono-photon signatures at Belle II in these two scenarios are presented in Sec.~\ref{sec:belle2}. Searches for LLPs in the proposed far detectors, GAZELLE and GODZILLA, are studied in Sec.~\ref{sec:fardet}. We summarize our main results from the searches at Belle II and in its far detectors in Sec.~\ref{sec:results}. Finally, we conclude with a summary of our findings in Sec.~\ref{sec:concl}. The decay width formulas for the hidden vector mesons are collected in Appendix~\ref{app:decays}.

%\section{QCD-like hidden sector with a dark photon portal}\label{sec:model}

%\begin{itemize} 
%\item Scenario-1: Hidden pion dark matter models; 
%\item Scenario-2: Composite asymmetric dark matter models; 
%\item Mention the relevant model parameters; 
%\end{itemize}

\section{Theoretical framework and benchmark models}
\label{sec:models}

In this section, we review a class of dark sector models in which the DM candidate is a composite state of a strongly coupled hidden sector~\cite{Kribs:2016cew}, and in which the only renormalizable connection to the SM is a kinetic mixing between the dark photon and the SM photon~\cite{Fabbrichesi:2020wbt,Kuwahara:2023vfc}. Two benchmark models are considered: hidden pion DM (Scenario~I) in Sec.~\ref{sec:scenI} and composite asymmetric DM (Scenario~II) in Sec.~\ref{sec:scenII}. The common structure in hidden sectors of these two scenarios are defined in Sec.~\ref{sec:framework}. They share the same gauge group $SU(3)_D\times U(1)_D$, the number of dark flavors $N_f=3$ and the kinetic-mixing portal of Eq.~\eqref{eq:mixing}, and differ in the DM candidate, the hidden sector mass hierarchy, the hidden quark charge assignments, the early-Universe evolution and the production mechanism at colliders. Table~\ref{tab:scenarios} summarizes the two setups.

\begin{table}[t]
\caption{Comparison of the two benchmark model setups.  Ratios $r_\pi$,
$r_V$ are defined with respect to $m_{A'}$, $r_\pi \equiv m_{\pi_D}/m_{A'}$
and $r_V\equiv m_{V_D}/m_{A'}$.  The dagger marks the assumption of massless hidden quarks discussed in Sec.~\ref{sec:scenI}.}
\label{tab:scenarios}
\begin{center}
\begin{tabular}{lll}
\hline
Quantity & Scenario I (hidden pion DM) & Scenario II (composite ADM) \\
\hline
Gauge group      & $SU(3)_D\times U(1)_D$ & $SU(3)_D\times U(1)_D$ \\
Hidden quark content & $N_f=3$ massless$^\dagger$ Dirac & $N_f=3$ Dirac, \\
                  & quarks (see text)        & $m_{q_D}=m_{\pi_D}/2$ (heavy) \\
DM candidate     & hidden pion $\pi_D$ (SIMP) & lightest hidden baryon $N_D$ \\
Mass spectrum    & $m_{\pi_D}<m_{V_D}<2m_{\pi_D}<m_{A'}$ & $m_{A'}<m_{\pi_D}<m_{V_D}$ \\
Mass ratios      & $r_\pi=1/3$,\; $r_V=3/5$ & $r_\pi=1.2$,\; $r_V=2$ \\
Charge matrix $Q$ & $\mathrm{diag}(1,-1,-1)$ & $\frac13\,\mathrm{diag}(2,-1,-1)$ \\
$V_D$ production & on-shell $A'\to V_D\pi_D$ & off-shell $A'^*$ dark shower \\
$\alpha_D$       & $10^{-2}$                & $10^{-2}$ \\
$\Lambda_D$      & $\simeq 4\pi f_{\pi_D}/\sqrt{N_c}$ & $\simeq 4\pi f_{\pi_D}/\sqrt{N_c}$ \\
$\pi_D^0$ decays & stable ($\mathrm{Tr}\,Q=0$)& $\pi_D^0\to A'A'^{(*)}$ (anomaly)$^\dagger$ \\
\hline
\end{tabular}
\end{center}
\end{table}

\subsection{Theoretical framework}
\label{sec:framework}

We consider a dark sector with the gauge structure $\mathcal G_D \;=\; SU(N_c)_D \,\times\, U(1)_D$, 
%\begin{equation}
%  \mathcal G_D \;=\; SU(N_c)_D \,\times\, U(1)_D ,
%\end{equation}
where $SU(N_c)_D$ is a confining ``dark QCD'' and $U(1)_D$ an ``dark QED''. The matter content consists of $N_f$ Dirac hidden quarks $q_D$ transforming in the fundamental representation of $SU(N_c)_D$, together with the dark photon gauge field $A'_\mu$ of $U(1)_D$. Throughout we take
\begin{equation}
  N_c = 3, \qquad N_f = 3, \qquad \alpha_D \equiv \frac{e_D^2}{4\pi} = 10^{-2}\;
  \mathrm{(benchmark)} ,
\end{equation}
with $e_D$ the $U(1)_D$ gauge coupling. At low energies, the dark strong coupling confines at a scale $\Lambda_D$, hidden quark condensates form, and the chiral symmetry $SU(N_f)_L\times SU(N_f)_R$ breaks spontaneously to the diagonal subgroup $SU(N_f)_V$. The resulting pseudo-Nambu-Goldstone bosons are the hidden pions $\pi_D$, with decay constant $f_{\pi_D}$. The hadronic spectrum additionally contains hidden vector mesons $V_D$ (the analogues of the SM $\rho$ and $\omega$) and, for $N_c=3$, hidden baryons $N_D$.

\label{sec:portal}
The dark sector is coupled to the SM through the kinetic-mixing dark photon portal,
\begin{equation}
\label{eq:mixing}
  \mathcal L_{\rm portal} \;=\; -\,\frac{\epsilon}{2\cos\theta_W}\,
  B_{\mu\nu} F'^{\mu\nu}
  \;\simeq\; -\,\frac{\epsilon}{2}\, F_{\mu\nu} F'^{\mu\nu} ,
\end{equation}
where $F'_{\mu\nu}=\partial_\mu A'_\nu-\partial_\nu A'_\mu$ is the dark photon field strength,
$B_{\mu\nu}$ ($F_{\mu\nu}$) the SM hypercharge (photon) field strength, $\epsilon$ the dimensionless mixing parameter, and $\cos\theta_W$ is the cosine of weak mixing angle. After electroweak symmetry breaking, the second approximate form in Eq.~\eqref{eq:mixing} applies for $m_{A'}\ll m_Z$, and this is the convention used for all numerical work below. 

The dark photon is taken to be massive and its mass is generated by either a
St\"uckelberg mechanism or a dark Higgs vacuum expectation value, which is not relevant for the searches discussed here, and $m_{A'}$ is treated as a free parameter in the sub-GeV to few-GeV range. The mixing of Eq.~\eqref{eq:mixing} induces the decay of $A'$ into SM fermion pairs,
\begin{equation}
\label{eq:Aprime-width}
  \Gamma(A'\to f\bar f) \;=\;
  \frac{\epsilon^2\,\alpha}{3}\, m_{A'}\, N_c^f\,
  \left(1+\frac{2m_f^2}{m_{A'}^2}\right)
  \sqrt{1-\frac{4m_f^2}{m_{A'}^2}}\, Q_f^2 ,
\end{equation}
where $Q_f$ is the fermion electric charge and $N_c^f$ its number of colors. This width is the basic input to the long-lived $A'$ below, but whether the $A'$ itself is long-lived depends on the dark-sector mass hierarchy. In Scenario~II ($m_{A'}<m_{\pi_D}<m_{V_D}$, Sec.~\ref{sec:scenII}), no dark decay channel of $A'$ is open, so it decays only into SM states via the kinetic-mixing and has a macroscopic proper lifetime, $\tau_{A'}=1/\Gamma_{A'\to{\rm SM}}$, for $\epsilon\sim 10^{-3}-10^{-4}$ and $m_{A'}\sim 0.1-3$~GeV. However, in Scenario~I ($m_{\pi_D}<m_{V_D}<2m_{\pi_D}<m_{A'}$, Sec.~\ref{sec:scenI}), the on-shell dark channel $A'\to \pi^{+}_D \pi^{-}_D$ and $A'\to V_D\pi_D$ are open and are driven by the dark coupling $\alpha_D$, so that they dominate over the $\epsilon^2$-suppressed SM channels and the $A'$ decays promptly inside the dark sector. The long-lived state is then the hidden vector meson, whose dark two-body decay channel $V_D\to\pi_D\pi_D$ is kinematically closed as shown in Eq.~\eqref{eq:hierarchy-I} below and therefore decays only into SM states through the same $\epsilon^2$-suppressed mixing. 

We define the relevant notations in the low-energy QCD-like hidden sector below: hidden pion $\pi_D$ ($\pi_D^0,\pi_D^\pm$), hidden vector meson $V_D$
($V_D^0,V_D^\pm$), hidden baryon $N_D$, hidden pion decay constant $f_{\pi_D}$, hidden confinement scale $\Lambda_D$, and hidden-local-symmetry (HLS) coupling $g$
(defined below). 
%; the benchmark points (BPs) are defined in Sec.~\ref{sec:belle2}.
Both scenarios share the same low-energy chiral effective field theory, with hidden vector mesons incorporated through the HLS formalism~\cite{Bando:1984ej,Harada:2003jx,Ecker:1989yg,Meissner:1987ge}. At the leading order, the chiral Lagrangian~\cite{Scherer:2002tk,Gasser:1983yg} is
\begin{equation}
\label{eq:chiral}
  \mathcal L_\chi \;=\;
  \frac{f_{\pi_D}^2}{4}\left\langle
    D_\mu \Sigma\, D^\mu \Sigma^\dagger \right\rangle
  \;+\;
  \frac{B\,f_{\pi_D}^2}{4}\left\langle
    \mathcal M\,\Sigma^\dagger + \Sigma\,\mathcal M^\dagger
  \right\rangle ,
\end{equation}
where $\langle\cdots\rangle$ denotes the flavor trace, $\mathcal M$ the hidden quark mass matrix and $B$ the dimensionful chiral low-energy constant that normalizes the hidden quark condensate, $B\simeq\langle\bar q_Dq_D\rangle/f_{\pi_D}^2$. At the leading order in hidden quark mass, the second term of Eq.~\eqref{eq:chiral} gives the hidden sector analogue of the Gell-Mann--Oakes--Renner (GMOR) relation, $m_{\pi_D}^2=2B\,m_{q_D}$. With $B\sim\Lambda_D^3/f_{\pi_D}^2$, this reproduces the parametric pion-mass relation of Sec.~\ref{sec:scenI}. In terms of the nonlinear field
\begin{equation}
\label{eq:sigma}
  \Sigma(x) \;=\; \exp\!\left(\frac{2i\,\pi_D^a(x) T^a}{f_{\pi_D}}\right),
  \qquad \left\langle T^a T^b\right\rangle = \frac12\,\delta^{ab}. 
\end{equation} 
The anomalous Wess-Zumino-Witten couplings between dark photons, hidden vector mesons and hidden pions provide the theoretical input for the anomalous decays~\cite{Wess:1971yu,Witten:1983tw,Kaymakcalan:1983qq}, the SIMP $3\to 2$ annihilation, and the semi-annihilation discussed below~\cite{Berlin:2018tvf}. We denote this gauged Wess--Zumino--Witten term by $\mathcal L_{\rm WZW}$; its explicit operator structure and normalization follow Ref.~\cite{Kuwahara:2023vfc}.  

The decay width formulas of long-lived hidden vector mesons, $V_D^0$ and $V_D^\pm$ in both scenarios, are collected in the Appendix~\ref{app:decays}. Two classes of channel dominate for the hidden vector mesons of a strongly interacting hidden sector: the two-body decay of the neutral hidden vector meson into SM lepton pairs, $V_D^0\to\ell^+\ell^-$, which proceeds through the $V_D^0-A'-\gamma$ mixing chain [Eq.~\eqref{eq:Vll}], and the three-body decay of the charged hidden vector mesons into a hidden pion plus a lepton pair, $V_D^\pm\to\pi_D^\pm\ell^+\ell^-$, through an off-shell dark photon [Eqs.~\eqref{eq:dGamma}--\eqref{eq:Asll}]. The SM hadronic modes follow from the measured $R$-ratio [Eq.~\eqref{eq:R1}]. Every $V_D$ channel to the SM states is suppressed by $\epsilon^2$. Moreover, the three-body channels also suffer from phase space and off-shell propagator suppression. Therefore, for $10^{-4}\lesssim\epsilon\lesssim10^{-3}$, the $V_D$ decay lengths are macroscopic (meter scale for lighter benchmarks)~\cite{Kuwahara:2023vfc,Poulin:2016anj}. This is the property exploited by the
Belle~II displaced vertex (DV) search (Sec.~\ref{sec:belle2}) and by the far-detector program (Sec.~\ref{sec:fardet}). 

\subsection{Scenario I: hidden pion dark matter}
\label{sec:scenI}

In this scenario, the hidden pions are the pseudo-Nambu--Goldstone bosons of  spontaneous breaking of $SU(3)_L\times SU(3)_R\to SU(3)_V$ and are themselves the DM
candidate~\cite{Hochberg:2014dra,Hochberg:2014kqa}. The hidden quarks in the fundamental representation of $SU(3)_D$ are massless at leading order~\cite{Co:2016akw}, they condense at the scale
$\Lambda_D$~\cite{Scherer:2002tk,Gasser:1983yg}, and the unbroken vector symmetry protects the hidden pions from decay, so that they are cosmologically stable. Since the hidden quarks are massless in this limit, the hidden pion mass is not a parameter of the hidden quark Lagrangian and it is the order parameter of a small explicit breaking. 

That breaking is parametrized by a hidden quark mass $m_{q_D}\ll\Lambda_D$, which generates the
GMOR relation obtained from Eq.~\eqref{eq:chiral},
\begin{equation}
\label{eq:pionmass}
  m_{\pi_D}^2 \;=\; 2B\,m_{q_D} \;\sim\; \frac{m_{q_D}\,\Lambda_D^3}{f_{\pi_D}^2} ,
\end{equation}
with $B\sim\Lambda_D^3/f_{\pi_D}^2$ the chiral low-energy constant. The independent inputs of this scenario are $m_{\pi_D}$ and the ratio $m_{\pi_D}/f_{\pi_D}$. The benchmark values of $m_{\pi_D}/f_{\pi_D} = 3$ and $4\pi$ used in Secs.~\ref{sec:belle2} and~\ref{sec:fardet} span the range from the moderately coupled chiral regime to the extreme case in which the chiral expansion is lost, the bound of naive dimensional analysis (NDA) being $m_{\pi_D}/f_{\pi_D}\sim4\pi/\sqrt{N_c}\simeq7$~\cite{Manohar:1983md,Georgi:1992dw},
and $4\pi$ serving as the upper end of the scan.
Together with $\Lambda_D\simeq4\pi f_{\pi_D}/\sqrt{N_c}$ (Table~\ref{tab:scenarios}),
Eq.~\eqref{eq:pionmass} fixes the hidden quark mass that corresponds to the benchmarks,
\begin{equation}
\begin{split}
  m_{q_D} \;&\sim\; \frac{N_c^{3/2}}{(4\pi)^3}\,
  \frac{m_{\pi_D}}{f_{\pi_D}}\, m_{\pi_D}
  \;\simeq\; 2\text{--}33~\mathrm{MeV}\\
  &\text{for}\quad m_{\pi_D}=0.3\text{--}1~\mathrm{GeV},\quad
  \frac{m_{\pi_D}}{f_{\pi_D}}=3\text{--}4\pi ,
\end{split}
\end{equation}
two to three orders of magnitude below $\Lambda_D$.  This separation of scales is what makes the hidden pions genuine pseudo-Nambu--Goldstone bosons and keeps the chiral expansion of Sec.~\ref{sec:framework} under control. In this scenario, the hidden quark mass does not enter the event generation directly, the benchmark inputs are $m_{\pi_D}$, $m_{\pi_D}/f_{\pi_D}$, $\alpha_D$ and $\epsilon$. 

The charge matrix is chosen so that its square is proportional to the unit matrix,
\begin{equation}
  Q_{\rm SIMP}=\mathrm{diag}(1,-1,-1),
  \qquad Q_{\rm SIMP}^2=\mathbf 1 ,
\end{equation}
because the anomalous $\pi_D^0A'A'$ amplitude is proportional to
$\mathrm{Tr}(Q^2T^3)$~\cite{Kuwahara:2023vfc,Berlin:2018tvf,Hochberg:2015vrg}. With
$Q^2\propto\mathbf 1$, this coupling vanishes identically, so that the neutral hidden pion, like the charged ones, is stable and the dark sector does not dissipate energy through the anomaly.

The mass hierarchy in the hidden sector adopted in this work is
\begin{equation}
\label{eq:hierarchy-I}
  m_{\pi_D} \;<\; m_{V_D} \;<\; 2\,m_{\pi_D} \;<\; m_{A'} ,
  \qquad
  \frac{m_{A'}}{m_{\pi_D}}=3,\qquad
  \frac{m_{V_D}}{m_{\pi_D}}=1.8 .
\end{equation}
The first inequality forbids the invisible dark decay $V_D\to\pi_D\pi_D$~\cite{Kuwahara:2023vfc},
while the last one allows the on-shell decay $A'\to V_D\,\pi_D$ that constitutes the signal process of Secs.~\ref{sec:belle2} and~\ref{sec:fardet}. The hidden vector mesons are the resonance states of the spectrum and obey the KSRF relation~\cite{Kawarabayashi:1966kd,Riazuddin:1966sw}
\begin{equation}
\label{eq:ksrf}
  m_{V_D}^2 \;=\; 2\,g^2 f_{\pi_D}^2 ,
\end{equation}
so that with $m_{V_D}/m_{\pi_D}=1.8$, one has $g\simeq3.8$ for $m_{\pi_D}/f_{\pi_D}=3$ and $g\simeq16$ for $4\pi$. The latter value shows that $m_{\pi_D}/f_{\pi_D}=4\pi$ already lies beyond the perturbative regime. Since $m_{V_D}<2m_{\pi_D}$, hidden vector mesons may dominantly decay to SM states through the dark photon portal, making them long-lived. 

The $A'\to\pi_D^+\pi_D^-$ and $A'\to V_D\pi_D$ decays originate in different terms of the low-energy effective Lagrangian of Sec.~\ref{sec:framework}.  The first follows from the chiral Lagrangian $\mathcal L_\chi$ of Eq.~\eqref{eq:chiral}: gauging $\mathcal L_\chi$ with respect to $U(1)_D$, i.e.\
$D_\mu\Sigma=\partial_\mu\Sigma-i e_D A'_\mu[Q,\Sigma]$ with the hidden pion field normalized as in
Eq.~\eqref{eq:sigma}, gives the direct coupling of the dark photon to a hidden pion pair, 
\begin{equation}
\label{eq:Apipp}
  \mathcal L_{A'\pi_D\pi_D} \;=\; -\,2\,i\,e_D\,A'_\mu\,
  \mathrm{Tr}\!\left(Q\left[\pi_D,\partial^\mu\pi_D\right]\right),
\end{equation}
and hence the channel $A'\to\pi_D^+\pi_D^-$. 
Through hidden vector-meson dominance, the same coupling also introduces the $A'-V_D$ mixing that multiplies this amplitude by the factor $[1-(m_{A'}/m_{V_D})^2]^{-2}$. The transition $A'\to V_D\pi_D$ arises from the Wess-Zumino-Witten term of Sec.~\ref{sec:framework}, gauged under the hidden local symmetry, which contains, together with the $V_D V_D\pi_D$ and $V_D\pi_D\pi_D$ vertices, the three-point coupling of one dark photon, one hidden vector meson and one hidden pion,
\begin{equation}
\label{eq:ApVpi}
  \mathcal L_{A'V_D\pi_D} \;=\; -\frac{3\,e_D\,g}{8\pi^2 f_{\pi_D}}\,
  \epsilon^{\mu\nu\rho\sigma}\,\partial_\mu A'_\nu\,
  \mathrm{Tr}\!\left(\{Q,V_\rho\}\,\partial_\sigma\pi_D\right),
\end{equation}
whose normalization is fixed by the Wess-Zumino-Witten action, and which, together with the $A'A'\pi_D$ and $\pi_D\pi_D\pi_D$ terms of the same action, is the origin of the anomalous $\pi_D^0A'A'$ coupling discussed in Sec.~\ref{sec:scenII}.

In the early Universe, the hidden pions freeze out through $3\to2$ number-changing annihilation generated by the Wess-Zumino-Witten term, together with the semi-annihilation
$\pi_D\pi_D\to\pi_DV_D$ that is open because $m_{V_D}<2m_{\pi_D}$, naturally reproducing the observed relic
abundance~\cite{Hochberg:2014dra,Hochberg:2014kqa,Hochberg:2015vrg,Choi:2018iit,Katz:2020ywn}.
The abundance is controlled by the rate at which the hidden vector mesons decay into the SM, i.e.\
by the kinematic mixing parameter $\epsilon$, while the dark photon keeps the two sectors in kinetic equilibrium down to
freeze-out. The same self-interactions are bounded by cluster observations,
\begin{equation}
  \frac{\sigma_{\rm self}}{m_{\pi_D}} \;\lesssim\; 1\ \mathrm{cm^2/g} ,
\end{equation}
a constraint that the SIMP benchmark points must
satisfy~\cite{Spergel:1999mh,Tulin:2017ara,Clowe:2003tk,Markevitch:2003at,Randall:2008ppe,Kaplinghat:2015aga}.

\subsection{Scenario II: composite asymmetric dark matter}
\label{sec:scenII}

The composite ADM scenario addresses the coincidence of the DM and baryon abundances,
$\Omega_{\rm DM}\simeq 5\,\Omega_b$~\cite{Das:2024tmx}, relating the two asymmetries instead of relying on a thermal freeze-out. The DM candidate is the lightest hidden baryon $N_D$, whose stability was derived from accidental symmetry from global hidden baryon number conservation. The asymmetry is shared with the visible sector through portal operators that carry $B-L$ and couple a hidden baryon to a SM lepton doublet and the Higgs doublet, e.g.\ $(U'D'D')(LH)/M^3$, where $U'$ and $D'$ are the up-type and down-type hidden quarks, i.e.\ the three Dirac flavours $q_D=(U',D',D')$ with $U(1)_D$ charges $(2/3,-1/3,-1/3)$ as in Table~\ref{tab:scenarios}. They carry the same $B-L$ charges as the SM quarks, so that the operator is neutral under $B-L$ and transfers the asymmetry from the visible to the hidden sector~\cite{Das:2024tmx,Kamada:2021cow}. Here, \(M\) is the ultraviolet cutoff of the dimension-\(7\) portal operator.  
%(the mass of the heavy mediators, not a dark-sector particle),whose coefficient is fixed to \(1/M^3\) by dimensional analysis.

Once the sharing is complete, the DM mass is predicted to be $m_{N_D}\simeq17/N_f$~GeV~\cite{Das:2024tmx}, i.e.\ in the few-GeV range, so that the mass hierarchy of hidden baryons lies far above the hidden mesons, $m_{N_D}\gg m_{V_D}$ and $N_D$ is never produced on shell in the processes considered here. In the hot early Universe, the symmetric pairs annihilate efficiently into hidden pions,
$N_D\bar N_D\to\pi_D\pi_D$~\cite{Francis:2018xjd}, and only the asymmetric component survives to the present day, so that the density ratio is set by the mass ratio
\begin{equation}
  \frac{\Omega_{\rm DM}}{\Omega_b} \;\simeq\; \frac{m_{N_D}}{m_N} ,
\end{equation}
with $m_N$ the nucleon
mass~\cite{Lonsdale:2017mzg,Lonsdale:2018xwd,Ibe:2018juk,Ibe:2021gil,Francis:2018xjd,Kribs:2016cew}.

The hidden quarks in this scenario are massive and qualitatively different from those of Scenario~I. Their Dirac masses are generated together with $\Lambda_D$, by a dark Higgs expectation value, by the St\"uckelberg mechanism or by the condensation itself, and are comparable to the confinement scale~\cite{Das:2024tmx,Kamada:2021cow},
\begin{equation}
  m_{q_D} \;\simeq\; \frac{m_{\pi_D}}{2} \;\sim\; \Lambda_D ,
\end{equation}
so that chiral symmetry is strongly broken and the hidden pions are not light
pseudo-Nambu--Goldstone bosons. The GMOR relation of Eq.~\eqref{eq:pionmass} therefore does not apply here: $m_{\pi_D}$ and $m_{\pi_D}/f_{\pi_D}$ are independent spectrum inputs and the HLS Lagrangian of Sec.~\ref{sec:framework} is used as a parametrization of the hidden meson spectrum. The same benchmark grid $m_{\pi_D}/f_{\pi_D}=3$ and $4\pi$ is adopted to allow a direct comparison with Scenario~I.

The charge matrix now mimics the SM quark charges,
\begin{equation}
  Q_{\rm ADM}=\tfrac13\,\mathrm{diag}(2,-1,-1),
  \qquad Q_{\rm ADM}^2\not\propto\mathbf 1 ,
\end{equation}
so that the anomalous coupling $\pi_D^0A'A'$, proportional to $\mathrm{Tr}(Q^2T^3)$, no longer vanishes~\cite{Kuwahara:2023vfc}. This is a requirement of the scenario rather than an accident: the entropy of the hidden sector must be released into the visible sector, and the chain that accomplishes this is $N_D\bar N_D\to\pi_D\pi_D$, followed by anomalous decay $\pi_D^0\to A'A'^{(\ast)}$ and by subsequent decay of the dark photons into SM leptons through kinetic mixing~\cite{Fabbrichesi:2020wbt}. Without this release, the hidden pions would survive as dark radiation, and the scenario would be excluded by constraints on $\Delta N_{\rm eff}$ and by the CMB observations~\cite{Blennow:2012de,Poulin:2016anj}.

The mass hierarchy in Scenario~II is inverted with respect to Scenario~I,
\begin{equation}
\label{eq:hierarchy-II}
  m_{A'} \;<\; m_{\pi_D} \;<\; m_{V_D},
  \qquad
  r_\pi\equiv\frac{m_{\pi_D}}{m_{A'}}=1.2,\qquad
  r_V\equiv\frac{m_{V_D}}{m_{A'}}=2 .
\end{equation}
The two ratios $r_\pi=1.2$ and $r_V=2$ are not predicted by the model; they are benchmark values chosen for the present analysis, together with $m_{\pi_D}$ and $m_{\pi_D}/f_{\pi_D}$ which are the ones used in Secs.~\ref{sec:belle2} and~\ref{sec:fardet}.

\section{Displaced vertex and mono-photon signatures at Belle II}
\label{sec:belle2}

\subsection{Structures of Belle II detectors and the regions to detect LLPs}

The Belle~II detector is a large-solid-angle magnetic spectrometer. The subsystems most relevant to the analyzes in this work are: a tracking system composed of six layers of vertex detectors (VXD), which includes two inner layers of silicon pixel detectors (PXD) and four outer layers of silicon strip vertex detectors (SVD) and a 56-layer central drift chamber (CDC) covering a polar angle range of $17^\circ$ to $150^\circ$.
The electromagnetic calorimeter (ECL), consisting of CsI(Tl) crystals with an upgraded waveform-sampling readout designed to suppress beam-induced background, covers polar angles from $12^\circ$ to $155^\circ$. It is located inside a superconducting solenoid coil that provides a $1.5\,$T magnetic field. Inefficient gaps exist in the ECL between the endcaps and barrel for polar angles of $31.3^\circ-32.2^\circ$ and $128.7^\circ-130.7^\circ$. Outside the magnet coil, an iron flux-return yoke is instrumented with resistive plate chambers and plastic scintillators for the detection of $K^0_L$ mesons, neutrons, and muons (KLM); this system covers a polar angle range of $25^\circ-145^\circ$~\cite{Duerr:2019dmv}.

In order to search for long-lived particles (LLPs), the detection region of Belle II is divided into five key zones based on the radial distance $R_{xy}$ of the decay vertex in the plane perpendicular to the $z$-axis: 
%Region Definition, LLP Detection and Background Analysis for Belle II Detector
\begin{itemize}
\item\textbf{$R_{xy}<$0.2\,cm:} 
This region is adjacent to the interaction point (IP). The detection of LLPs in this region relies on the PXD and SVD to reconstruct tiny DVs. This region has extremely high SM backgrounds and beam-induced backgrounds, including spurious DVs produced by $B$ meson decays and random signals generated by beam-gas interactions. All of these backgrounds need to be rigorously modeled and suppressed using multivariate analysis techniques. 

\item\textbf{0.2\,cm~$<R_{xy}<$~0.9\,cm:} 
This region is located inside the beam-pipe vacuum. LLP detection in this region uses the PXD and SVD for DV reconstruction. The vacuum environment eliminates the possibility of particles interacting with detector materials, and the sufficient distance from the IP minimizes interference from SM hadronic decays. Backgrounds in this region are negligible, which is attributed to the absence of detector materials and sufficient separation from the IP. Therefore, it becomes the optimal clean region for LLP detection, especially suitable for studying light LLPs with moderate lifetimes.

\item\textbf{0.9\,cm~$<R_{xy}<$~17\,cm:} 
%This region covers the beam pipe, support structures VXD and the inner wall of CDC. 
LLP detection in this region relies on the SVD and the inner layer of the CDC. This region has complex and high backgrounds (including conversion backgrounds and hadronic interaction backgrounds). Therefore, the electron final state of the LLP decays in this region should be excluded to ensure the reliability of LLP detection results.

\item\textbf{17\,cm~$<R_{xy}<$~60\,cm:} 
This region is the main body of the CDC, which is characterized by high DV reconstruction efficiency and comprehensive particle identification. Backgrounds in this region are moderate and can be effectively controlled through appropriate selection techniques. Thus, it becomes the primary region for LLP detection in the Belle~II detector, capable of adapting to various LLP final states.

\item\textbf{60\,cm~$<R_{xy}<$~150\,cm:} 
This region covers the outer CDC, the ECL and the inner KLM. Because of the severe bending of tracks in the outer CDC and the absence of vertexing capability in the ECL and the KLM, DVs cannot be reconstructed here. Backgrounds in this region are low, but a displaced decay occurring in it lies outside the fiducial volume of the DV search, which requires the vertex to satisfy $0.9\,\text{cm}<R<60\,\text{cm}$ (Table~\ref{tab:trigger_conditions}), and is therefore not used for that search. 

\item\textbf{$R_{xy}>$~150\,cm:} 
This region is only covered by the KLM. LLP detection in this region relies on shower identification technology to identify muon or hadron products produced by LLP decays. The iron yoke structure and scintillator detectors of the KLM have limited sensitivity to low-momentum particles, which limits its detection capability. Although backgrounds in this region are low, due to the limitations of its inherent detection capability, it only serves as a supplementary detection region to complement the main LLP detection regions. 
\end{itemize}

\subsection{Kinematic distributions of the two signal scenarios}

The single hidden vector meson events of Scenario~I and dark shower events of Scenario~II are generated in two chains. First of all, the UFO model files for these two signal scenarios are generated from FeynRules~\cite{Alloul:2013bka}. 
For Scenario~I, the dark photon is produced in $e^+\!e^-\to A'\gamma$ with MadGraph\_aMC@NLO~\cite{Alwall:2014hca}, and we implement the on-shell dark cascade $A'\to V_D\pi_D$ followed by the two-body $V_D^0\to\ell^+\ell^-$ and three-body $V_D^\pm\to\pi_D^\pm\ell^+\ell^-$ decays of the hidden vector mesons in Pythia8~\cite{Sjostrand:2014zea}. The branching fractions and reference lifetimes are set sample by sample, and the hidden meson masses follow the reference spectra of Table~\ref{tab:scenarios}.  For Scenario~II, the dark quarks are produced directly, $e^+\!e^-\to q_D\bar q_D$, using MadGraph\_aMC@NLO, and the dark shower and hadronization of hidden partons into hidden hadrons are generated by the \texttt{HiddenValley} module~\cite{Carloni:2010tw,Carloni:2011kk} of Pythia8. The acceptance of the long-lived hidden vector mesons in the proposed far detectors is evaluated separately with the Displaced Decay Counter~\cite{Domingo:2023dew} of Sec.~\ref{sec:fardet}. In both chains, the hidden pions are treated as stable on detector scales. Therefore, the visible final state of a dark shower consists of the displaced decays of the hidden vector mesons, and the multiplicity used in the following is $N_{V_D}$, counting both the $V^0_D$ and $V^{\pm}_D$ states.

\begin{figure*}[htbp]
    \centering
    \setlength{\tabcolsep}{0pt}
    \begin{subfigure}{0.45\textwidth}
        \centering
        \includegraphics[width=\linewidth]{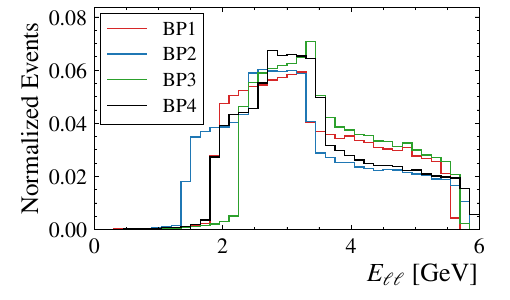}
    \end{subfigure}\hspace{0pt}
    \begin{subfigure}{0.45\textwidth}
        \centering
        \includegraphics[width=\linewidth]{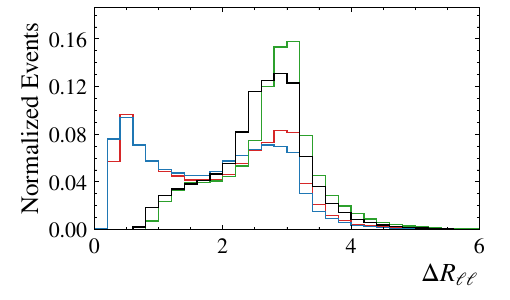}
    \end{subfigure}
    \\[0.2em]
    \begin{subfigure}{0.45\textwidth}
        \centering
        \includegraphics[width=\linewidth]{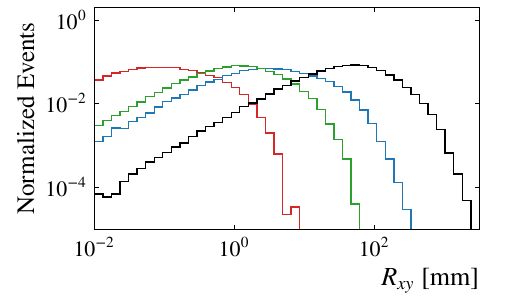}
    \end{subfigure}\hspace{0pt}
    \begin{subfigure}{0.45\textwidth}
        \centering
        \includegraphics[width=\linewidth]{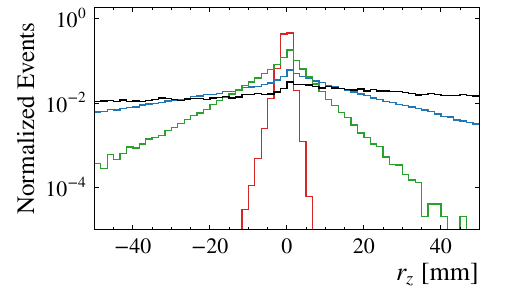}
    \end{subfigure}
    \\[0.2em]
    \begin{subfigure}{0.45\textwidth}
        \centering
        \includegraphics[width=\linewidth]{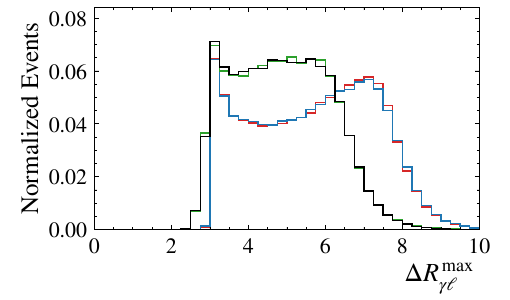}
    \end{subfigure}\hspace{0pt}
    \begin{subfigure}{0.45\textwidth}
        \centering
        \includegraphics[width=\linewidth]{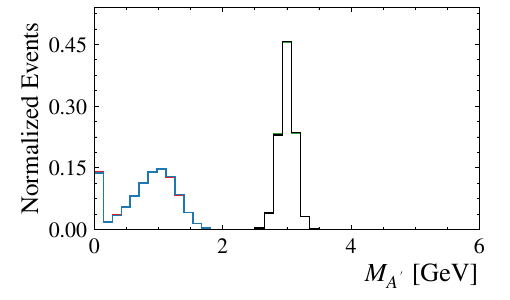}
    \end{subfigure}
    \\[0.2em]
    \begin{subfigure}{0.45\textwidth}
        \centering
        \includegraphics[width=\linewidth]{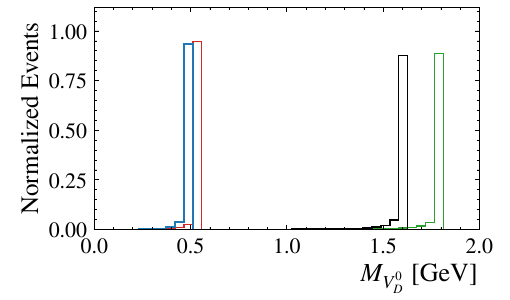}
    \end{subfigure}\hspace{0pt}
    \begin{subfigure}{0.45\textwidth}
        \centering
        \includegraphics[width=\linewidth]{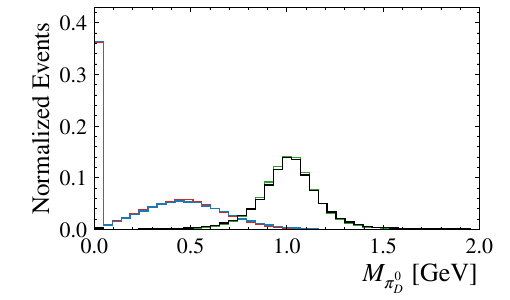}
    \end{subfigure}
\caption{Kinematic distributions for the two-body decay of long-lived \(V_D^0\), corresponding to the process \(e^+e^- \to A' \gamma\), \(A' \to V_D^0 \pi_D^0\), \(V_D^0 \to \ell^- \ell^+\) of BP1 to BP4. The eight panels show lepton pair total energy \(E_{\ell\ell}\), lepton pair angular distance \(\Delta R_{\ell\ell}\), transverse and longitudinal positions of the DV, \(R_{xy}\) and \(r_z\), maximum ISR photon-lepton angular distance \(\Delta R_{\gamma\ell}^{\text{max}}\), \(A'\) mass reconstructed from the ISR photon \(M_{A'}\), \(V_D^0\) mass reconstructed from the dilepton pair \(M_{V_D^0}\), and \(\pi_D^0\) mass reconstructed from the missing momentum \(M_{\pi_D^0}\).}
%Distributions are normalized across four benchmark points (BP1--BP4).}
%\(A'\) invariant mass, the \(V_D^0\) mass reconstructed from the dilepton pair \(M_{A'}\), and the \(\pi_D^0\) mass reconstructed from the missing momentum \(M_{\pi_D^0}\). Distributions are normalized across four benchmark points (BP1--BP4).}
  \label{fig:kinematic_2body}
\end{figure*}

\begin{figure*}[htbp]
    \centering
    \setlength{\tabcolsep}{0pt}
    \begin{subfigure}{0.45\textwidth}
        \centering
        \includegraphics[width=\linewidth]{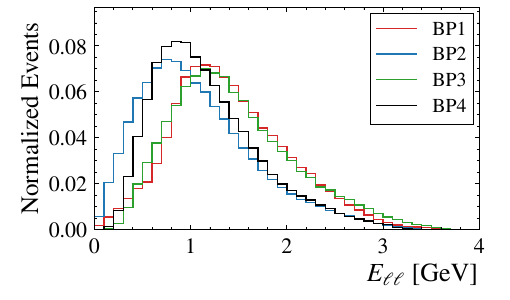}
    \end{subfigure}\hspace{0pt}
    \begin{subfigure}{0.45\textwidth}
        \centering
        \includegraphics[width=\linewidth]{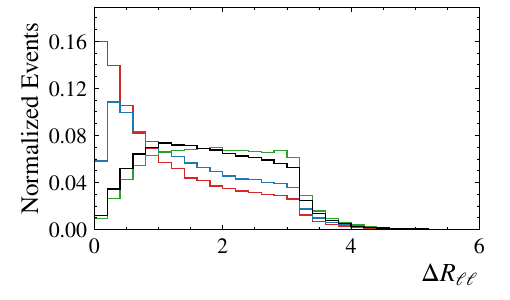}
    \end{subfigure}
    \\[0.3em]
    \begin{subfigure}{0.45\textwidth}
        \centering
        \includegraphics[width=\linewidth]{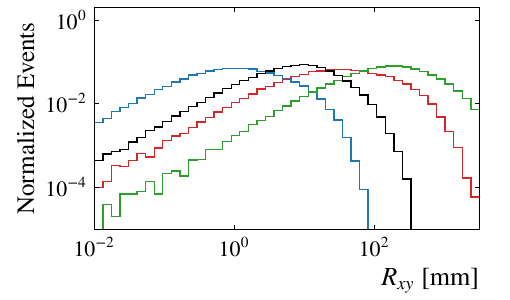}
    \end{subfigure}\hspace{0pt}
    \begin{subfigure}{0.45\textwidth}
        \centering
        \includegraphics[width=\linewidth]{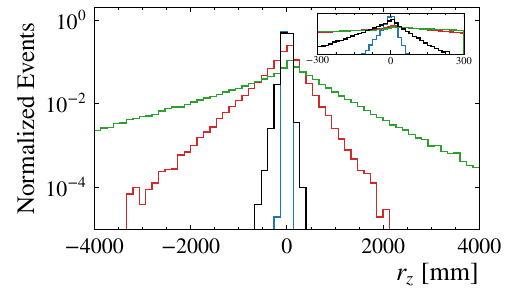}
    \end{subfigure}
    \\[0.3em]
    \begin{subfigure}{0.45\textwidth}
        \centering
        \includegraphics[width=\linewidth]{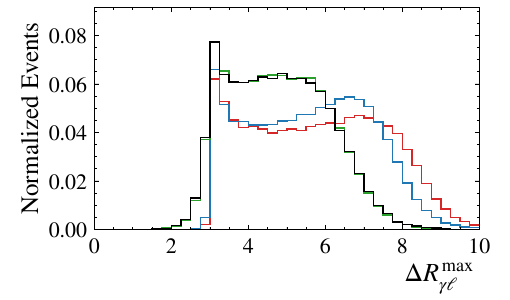}
    \end{subfigure}\hspace{0pt}
    \begin{subfigure}{0.45\textwidth}
        \centering
        \includegraphics[width=\linewidth]{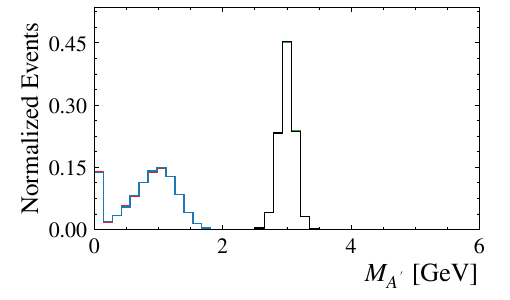}
    \end{subfigure}
 \caption{Kinematic distributions for the three-body decay of long-lived \(V_D^\pm\), corresponding to the process \(e^+e^- \to A' \gamma\), \(A' \to V_D^\pm \pi_D^\mp\), \(V_D^\pm \to \pi_D^\pm \ell^- \ell^+\). The six key observables and four BPs are the same as Fig.~\ref{fig:kinematic_2body}.} 
 %: lepton pair total energy \(E_{\ell\ell}\), lepton pair angular distance \(\Delta R_{\ell\ell}\), displaced vertex \(z\)-projection \(r_z\), maximum ISR photon-lepton angular distance \(\Delta R_{\gamma\ell}^{\text{max}}\), ISR photon energy in the center-of-mass frame, and reconstructed \(V_D^\pm\) invariant mass. Distributions are normalized across four benchmark points (BP1–BP4).}
  \label{fig:kinematic_3body}
\end{figure*}

In Scenario~I, we present normalized kinematic distributions for both two-body long-lived \(V_D^0\) decays and three-body long-lived \(V_D^\pm\) decays at Belle II for the processes quoted in the captions of Figs.~\ref{fig:kinematic_2body} and~\ref{fig:kinematic_3body}. Four benchmark points (BPs) of Scenario~I characterize the hidden sector parameters, spanning light (\(m_{\pi_D}=0.3\ \text{GeV}\)) and heavy (\(m_{\pi_D}=1.0\ \text{GeV}\)) hidden pion masses, and different kinetic mixing strengths. All four BPs share \(m_{A'}/m_{\pi_D} = 3\) and \(\alpha_D = 10^{-2}\), and differ in \((m_{\pi_D},\,m_{V_D}/m_{\pi_D},\,\epsilon,\,m_{\pi_D}/f_{\pi_D})\): 
%BP1 \((0.3\ \text{GeV},\,1.8,\,10^{-3},\,3)\), BP2 \((0.3\ \text{GeV},\,1.6,\,10^{-3},\,4\pi)\), BP3 \((1.0\ \text{GeV},\,1.8,\,10^{-4},\,3)\), and BP4 \((1.0\ \text{GeV},\,1.6,\,10^{-4},\,4\pi)\). 
\begin{itemize}
    \item[BP1:] \(m_{\pi_D} = 0.3\ \text{GeV}\), \(m_{A'}/m_{\pi_D} = 3\), \(m_{V_D}/m_{\pi_D} = 1.8\), \(\alpha_D = 10^{-2}\), \(\epsilon = 10^{-3}\), \(m_{\pi_D}/f_{\pi_D} = 3\); 
    \item[BP2:] \(m_{\pi_D} = 0.3\ \text{GeV}\), \(m_{A'}/m_{\pi_D} = 3\), \(m_{V_D}/m_{\pi_D} = 1.6\), \(\alpha_D = 10^{-2}\), \(\epsilon = 10^{-3}\), \(m_{\pi_D}/f_{\pi_D} = 4\pi\);
    \item[BP3:] \(m_{\pi_D} = 1.0\ \text{GeV}\), \(m_{A'}/m_{\pi_D} = 3\), \(m_{V_D}/m_{\pi_D} = 1.8\), \(\alpha_D = 10^{-2}\), \(\epsilon = 10^{-4}\), \(m_{\pi_D}/f_{\pi_D} = 3\);
    \item[BP4:] \(m_{\pi_D} = 1.0\ \text{GeV}\), \(m_{A'}/m_{\pi_D} = 3\), \(m_{V_D}/m_{\pi_D} = 1.6\), \(\alpha_D = 10^{-2}\), \(\epsilon = 10^{-4}\), \(m_{\pi_D}/f_{\pi_D} = 4\pi\).
\end{itemize}

The observables of Figs.~\ref{fig:kinematic_2body} and~\ref{fig:kinematic_3body} separate the two decay topologies. The lepton-pair energy $E_{\ell\ell}$ shows the clearest difference. In the two-body decay, the spectra turn on between $\simeq1.3$~GeV (BP2) and $\simeq2.2$~GeV (BP3) and peak between $2.6$ and $3.4$~GeV, while the three-body spectra are much softer, peaking at $0.75-1.15$~GeV (medians $1.0-1.35$~GeV), because the additional $\pi_D^\mp$ carries away a large fraction of the energy. Within each pair of masses, the point with the smaller $m_{V_D}/m_{\pi_D}=1.6$ (BP2, BP4) is systematically softer than its $1.8$ partner (BP1, BP3), as expected from the smaller splitting $m_{V_D}-m_{\pi_D}$. The leptons are moderately separated in the two-body decay, where $\Delta R_{\ell\ell}$ peaks at $0.5$ for the light pair (BP1, BP2; medians $1.9-2.0$) and at $2.9-3.1$ for the heavy pair (BP3, BP4; medians $2.7-2.8$), whereas in the three-body decay BP1 and BP2 are highly collimated (peak at $0.1-0.3$, a consequence of the strong boost of the intermediate $\pi_D^\pm$) and BP3 and BP4 are broader (medians $1.8$ and $1.9$). The transverse displacement $R_{xy}$ and the longitudinal one $r_z$ map directly onto the lifetime and the boost of the decaying vector hidden meson, and the two channels order the benchmarks differently: in the $V_D^0$ channel, BP1 is the shortest lived (median $R_{xy}=0.07$~mm and $|r_z|=0.44$~mm, $90\%$ of the events within $1.7$~mm in $z$) and BP4 the longest (median $R_{xy}=39$~mm and $|r_z|=110$~mm, extending to $\sim460$~mm), with BP3 and BP2 in between ($R_{xy}=1.0$ and $2.9$~mm, $|r_z|=3.5$ and $15$~mm). In the $V_D^\pm$ channel, the ordering is reversed and BP2 is now the shortest lived (median $R_{xy}=0.94$~mm and $|r_z|=5$~mm), followed by BP4, BP1 and BP3 ($R_{xy}=7.1$, $29$ and $155$~mm, $|r_z|=20$, $1.7\times10^2$ and $5.6\times10^2$~mm). The maximum separation $\Delta R^{\rm max}_{\gamma\ell}$ between the ISR photon and either lepton reflects the back-to-back $A'\gamma$ topology, peaking at $\simeq3$ for all BPs with tails up to $\sim10$ and slightly larger for BP1 and BP2.

The two-body decay topology also allows the new particle masses to be reconstructed, as shown in the final three panels of Fig.~\ref{fig:kinematic_2body}. All three mass reconstruction panels include the detector resolution, taken as $\sigma_E/E=1.5\%/\sqrt{E/\mathrm{GeV}}$ ($\simeq0.65\%$ at $5$~GeV) for the ISR photon~\cite{Adachi:2018qme} and $\sigma_p/p=0.0011\,p[\mathrm{GeV}]\oplus0.0025/\beta$ for the final-state leptons~\cite{Adachi:2018qme,Kang:2021oes}, which corresponds to a dilepton-mass resolution of $\simeq0.2\%$. The recoil mass against the ISR photon, $M_{A'}$, peaks at the true value ($0.9$ and $3.0$~GeV), its width being dominated by the photon energy resolution ($\sigma\simeq0.4~(0.13)$~GeV at $m_{A'}=0.9~ (3.0)$~GeV). The reconstructed pair is wider, $\sigma/m=5.9\%$ ($7.0\%$) at $m_{V_D^0}=0.54$ ($1.8$)~GeV, and its width is dominated by final-state radiation: photons radiated off the leptons are not included in the pair, so that $m_{\ell\ell}$ keeps its peak at the true $m_{V_D^0}$ but develops a long low-mass tail ($3.5\%$ and $4.7\%$ of the pairs lie below $0.9\,m_{V_D^0}$, and $1.9\%$ and $2.6\%$ below $0.8\,m_{V_D^0}$, for the two masses), which is what sets the low-mass tail of the $M_{V_D^0}$ panel.  The two additional panels reconstruct the daughter particles: one reconstructs the $V_D^0$ from the invariant mass of the $\ell^+\ell^-$ pair, $M_{V_D^0}^2=(p_{\ell^+}+p_{\ell^-})^2$, which peaks at the true $m_{V_D^0}=0.54$, $0.48$, $1.80$ and $1.60$~GeV for BP1, BP2, BP3 and BP4, respectively, with the low-mass tail of final-state radiation discussed above, while the other reconstructs the $\pi_D^0$ by four-momentum conservation between the reconstructed $A'$ and the final-state leptons, 
%$p_{\pi_D^0}=p_{A'}-p_{\ell^+}-p_{\ell^-}$ with $p_{A'}=P_{\rm beam}-p_\gamma$, 
giving a missing mass $M_{\pi_D^0}$ that peaks at $m_{\pi_D^0}=0.3$~GeV (BP1, BP2) and $1.0$~GeV (BP3, BP4), whose width is dominated by the photon energy resolution. 
%The simultaneous recovery of the three masses for $e^+e^-\to A'\gamma$, $A'\to V_D^0\pi_D^0$, $V_D^0\to\ell^-\ell^+$ validates the reconstruction.  
For the three-body topology $A'\to V_D^\pm\pi_D^\mp$, $V_D^\pm\to\pi_D^\pm\ell^-\ell^+$, the final state contains two hidden pions, so that the missing momentum cannot be assigned to a single $\pi_D$. Therefore, we show only the six kinematic observables of Fig.~\ref{fig:kinematic_3body}, and the reconstruction method of $V_D^\pm$ and $\pi_D^\mp$ in this topology can be found in Ref.~\cite{Kang:2021oes}.

\begin{figure*}[tbp]
    \centering
    \setlength{\tabcolsep}{0pt}
    \begin{tabular}{cc}
        % 第一行
        \begin{subfigure}{0.45\textwidth}
            \centering
            \includegraphics[width=\linewidth]{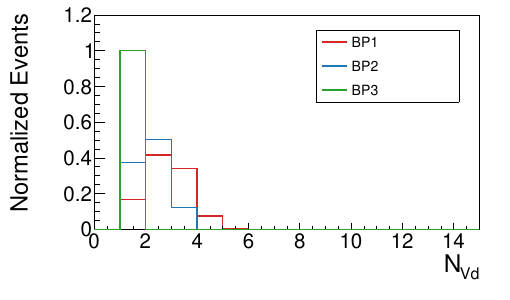}
        \end{subfigure}
        &
        \begin{subfigure}{0.45\textwidth}
            \centering
            % Rxy 已改双对数横轴（10^-4..3.16e4 mm），0-0.1mm 小图不再需要
            \includegraphics[width=\linewidth]{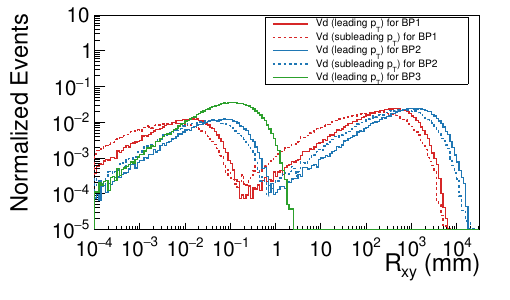}
        \end{subfigure}
        \\[0.3em]
        % 第二行 第一张图：Rz 图 + 插入小图
        \begin{subfigure}{0.45\textwidth}
            \centering
            % Rz 图内部叠小图
            \stackinset{l}{0.19\textwidth}{t}{0.03\textwidth}{%
                \includegraphics[width=0.28\textwidth]{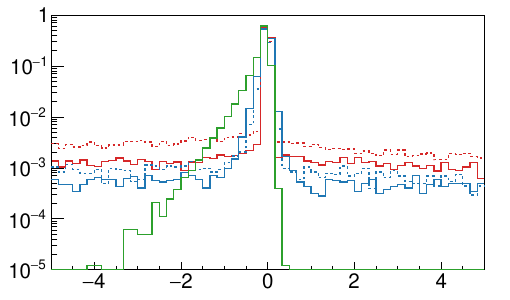}%
            }{\includegraphics[width=\linewidth]{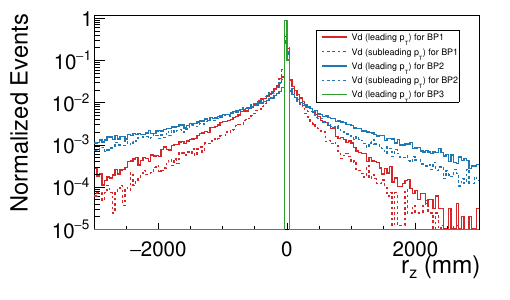}}
        \end{subfigure}
        &
        \begin{subfigure}{0.45\textwidth}
            \centering
            \includegraphics[width=\linewidth]{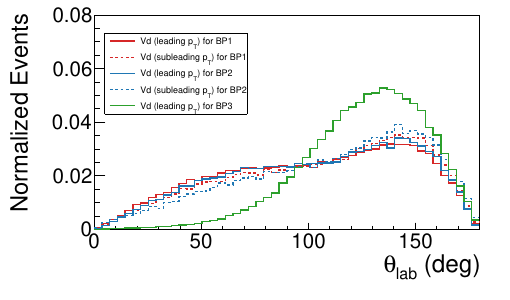}
        \end{subfigure}
    \end{tabular}
    \caption{Distributions of leading (solid) and subleading (dashed) $V_D$'s $p_\text{T}$ for BP1, BP2, and BP3 at Belle II including number of $V_D$ per event, $N_{V_D}$ (top-left), transverse decay length $R_{xy}$ (top-right), longitudinal flight distance $R_z$ (bottom-left) and polar angle $\theta_\text{lab}$ between the decay vertex position vector and the beam axis (bottom-right).}
    \label{fig:Vd_dist_BP123}
\end{figure*}

\begin{figure}[tbp] % 强制固定位置
    \centering
    \setlength{\tabcolsep}{0pt} % 彻底清零表格间距（核心：比3pt更小）
    
    \begin{subfigure}{0.45\textwidth} % 子图宽度适当放大，进一步填充空间
        \centering
        \includegraphics[width=\linewidth]{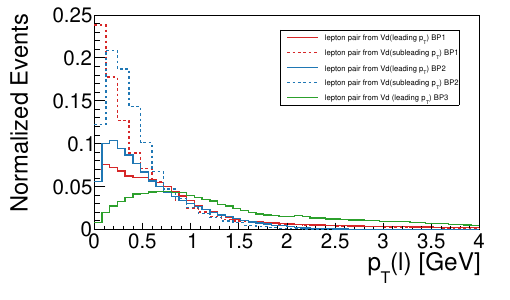}
    \end{subfigure}
    \hspace{0pt} % 子图间仅留2pt间隙（可改1pt/0pt，0pt则完全贴合）
    \begin{subfigure}{0.45\textwidth}
        \centering
        \includegraphics[width=\linewidth]{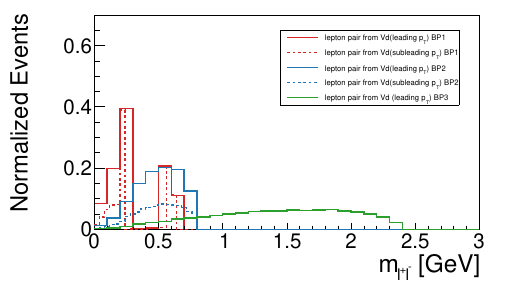}
    \end{subfigure}
    \vspace{0.3em} % 上下间隙也进一步减小（原0.5em→0.3em）}
    % 第二行：同上
    \begin{subfigure}{0.45\textwidth}
        \centering
        \includegraphics[width=\linewidth]{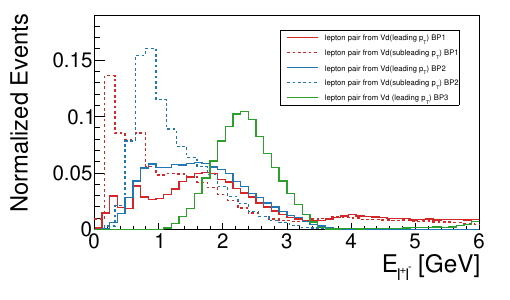 }
    \end{subfigure}
    \hspace{0pt}
    \begin{subfigure}{0.45\textwidth}
        \centering
        \includegraphics[width=\linewidth]{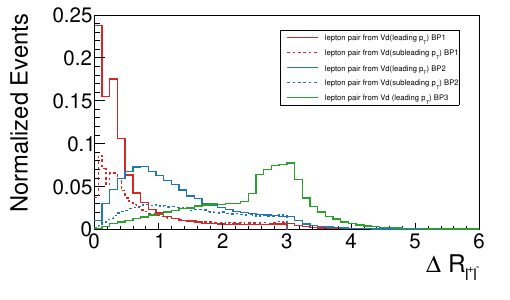}
    \end{subfigure}
\caption{Distributions of leading (solid) and subleading (dashed) decay lepton's $p_\text{T}$ for BP1, BP2, and BP3 at Belle~II including transverse momentum of leptons, $p_{T}(l)$ (top-left), invariant mass of lepton pairs, $m_{l^+l^-}$ (top-right), total energy of lepton pairs, $E_{l^+l^-}$ (bottom-left) and angular separation between leptons, $\Delta R_{l^+l^-}$ (bottom-right).}
  \label{fig:Vd_distributions}
\end{figure}

In Scenario~II, three BPs characterize the dark shower events with the mass hierarchy \(m_{A'}<m_{\pi_D}<m_{V_D}\). All three BPs share \(m_{A'}/m_{\pi_D} = 5/6\), \(m_{V_D}/m_{\pi_D} = 5/3\), \(\alpha_D = 10^{-2}\) and differ in \((m_{\pi_D},\,\epsilon,\,m_{\pi_D}/f_{\pi_D})\): 
%spanning \(m_{\pi_D}=0.36\), \(1.2\) and \(3.6\ \text{GeV}\) (i.e.\ \(m_{A'}=0.3\), \(1\) and \(3\ \text{GeV}\)) with the mass hierarchy \(m_{A'}<m_{\pi_D}<m_{V_D}\):
\begin{itemize}
    \item[BP1:] \(m_{\pi_D} = 0.36\ \text{GeV}\), \(\epsilon = 10^{-3}\), \(m_{\pi_D}/f_{\pi_D} = 3\); 
    \item[BP2:] \(m_{\pi_D} = 1.2\ \text{GeV}\), \(\epsilon = 10^{-4}\), \(m_{\pi_D}/f_{\pi_D} = 3\);
    \item[BP3:] \(m_{\pi_D} = 3.6\ \text{GeV}\), \(\epsilon = 10^{-4}\), \(m_{\pi_D}/f_{\pi_D} = 4\pi\).
\end{itemize}
Here, \(m_{\pi_D}\) sets the multiplicity and the boost, \(\epsilon\) and \(m_{\pi_D}/f_{\pi_D}\) change the lifetimes in fixed production kinematics, \(c\tau\propto\epsilon^{-2}\) and, through \(g=m_{V_D}/(\sqrt{2}f_{\pi_D})\), \(c\tau_2\propto(m_{\pi_D}/f_{\pi_D})^{2}\) but \(c\tau_3\propto(m_{\pi_D}/f_{\pi_D})^{-4}\). Therefore, the intermediate-lived (BP1), long-lived (BP2) and short-lived (BP3) regimes, \(c\tau_3=83\), \(926\) and \(0.66\)~mm and \(c\tau_2=2.8\,\mu\)m, \(52\,\mu\)m and \(0.24\)~mm.  The corresponding distributions of dark shower events are shown in Figs.~\ref{fig:Vd_dist_BP123} and~\ref{fig:Vd_distributions}.

%The kinematic distributions of the long-lived dark vector mesons $V_D$ for the three benchmark points are displayed in Fig.~\ref{fig:Vd_dist_BP123}, normalized to unity; 
In Fig.~\ref{fig:Vd_dist_BP123}, solid (dashed) lines denote the leading (subleading) $V_D$ ordered in transverse momentum. The multiplicity distribution (top-left) shows the number of long-lived vector mesons per event, $N_{V_D}$, whose mean decreases from $\langle N_{V_D}\rangle=2.3$ for BP1 to $1.6$ for BP2 and $0.8$ for BP3 as $m_{\pi_D}$ grows, the showers containing correspondingly fewer dark pions; BP3 is therefore composed of single-$V_D$ events and has only a leading curve, whereas $82\%$ and $59\%$ of the BP1 and BP2 events contain two or more hidden vector mesons and display leading and subleading curves. The double-logarithmic $R_{xy}$ panel (top-right) resolves the two components of the DV distribution: a prompt peak from the two-body $V_D^0\to\ell^+\ell^-$ decays, whose proper lifetime grows from $c\tau_2=2.8\,\mu$m (BP1) to $52\,\mu$m (BP2) and $0.24$~mm (BP3), and a displaced component from the three-body $V_D^\pm\to\pi_D^\pm\ell^+\ell^-$ decays with $c\tau_3=83$, $926$ and $0.66$~mm.  The median $R_{xy}$ of the leading $V_D$ is $92$~mm, $0.30$~m and $0.085$~mm, $90\%$ of the entries lying below $0.86$~m, $2.6$~m and $0.37$~mm, so that the BP2 tail reaches several metres while the distribution of BP3 is restricted within $R_{xy}\lesssim2$~mm. The $r_z$ distribution (bottom-left), plotted logarithmically on $\pm3$~m, follows the same hierarchy and is asymmetric between the two hemispheres, with the median $|r_z|$ of the leading $V_D$ equal to $53$, $174$ and $0.07$~mm. The polar angle $\theta_{\rm lab}$ of the decay vertex (bottom-right) peaks in the backward hemisphere ($\simeq140^\circ$) for all three BPs due to the boost of the laboratory frame. BP3 is strongly concentrated ($53\%$ within $120^\circ$--$160^\circ$), while BP1 and BP2 are smoother and more isotropic, reflecting their larger boosts.

The corresponding lepton distributions from the decays of $V_D$ are presented in Fig.~\ref{fig:Vd_distributions}. The lepton transverse momentum (top-left) is soft for BP1 and BP2, peaking at $0.1-0.2$~GeV with a median of $0.6$ and $0.5$~GeV, and much harder for BP3, which peaks at $\simeq0.7$~GeV and extends to $\simeq4$~GeV in accordance with the larger $V_D$ mass. The lepton-pair invariant mass (top-right) lies below the nominal $V_D$ mass in all BPs: it peaks at $\simeq0.25$~GeV for BP1 and at $\simeq0.55$~GeV for BP2, while BP3 gives the broadest and highest distribution, peaking at $\simeq1.9$~GeV and reaching the three-body endpoint $m_{V_D}-m_{\pi_D}\simeq2.4$~GeV. The energy of lepton-pair (bottom-left) follows the same pattern, peaking at $\simeq1.6-1.7$~GeV for the leading pairs of BP1 and BP2, with the subleading pairs softer ($0.2-0.9$~GeV), and at $\simeq2.3$~GeV for BP3, the largest of the three. The angular separation $\Delta R_{l^+l^-}$ (bottom-right) separates the BPs most clearly: the leptons of BP1 are highly collimated (peak in the first bin, median $0.31$), those of BP2 peak at $\simeq0.8$ (median $1.1$), and those of BP3 are widely separated (peak at $\simeq3.1$, median $2.6$).

\subsection{Trigger requirements and event selections}

\begin{table}[h]
\centering
\renewcommand{\arraystretch}{1.3}
\begin{tabular}{|l|l|}
\hline
Cut on       & Selections \\ \hline
Photons      & (i) $E_{\text{lab}} > 0.5$ GeV \\
(trigger)    & (ii) $17^\circ \le \theta_{\text{lab}} \le 150^\circ$ \\ \hline
Decay vertex & (i) $-55$ cm $\le z \le 140$ cm \\
             & (ii) $17^\circ \le \theta_{\text{lab}} \le 150^\circ$ \\ \hline
Electrons    & (i) both $p(e^+)$ and $p(e^-) > 0.1$ GeV \\
             & (ii) opening angle of pair $> 0.025$ rad \\
             & (iii) invariant mass of pair $m_{ee} > 0.03$ GeV \\ \hline
Muons        & (i) both $p_T(\mu^+)$ and $p_T(\mu^-) > 0.05$ GeV \\
             & (ii) veto $0.48$ GeV $\le m_{\mu\mu} \le 0.52$ GeV \\ \hline
Hadrons      & treat as muons \\   \hline            
\end{tabular}
\caption{The trigger requirement and event selections for the DV analysis of Scenario~I at Belle II.}
\label{tab:cuts}
\end{table}

The two scenarios differ in their trigger requirements and event selections, and we describe them in turn.  For Scenario~I, the events are required to pass the photon trigger of Table~\ref{tab:cuts}, and the DV criteria of the same table are then applied.  Following Refs.~\cite{Duerr:2019dmv,Kang:2021oes}, we assume that all backgrounds can be suppressed
to a negligible level by the criteria of Table~\ref{tab:cuts} and the DV of $V_D$ is optimistically reconstructed with $100\%$ efficiency in the vertex detector and the drift chamber. Both lepton flavours are retained, and the background-free windows are defined separately for each of them, since the dominant fake-vertex backgrounds differ.  For electron pairs, the clean windows follow the zones of Sec.~\ref{sec:belle2}: the beam-pipe vacuum volume $0.2<R_{xy}\le0.9$~cm is retained, while the interval $0.9<R_{xy}\le17$~cm is excluded, for the reasons given there.  For muon pairs and hadronic pairs (treated as muons), the window extends to $17$~cm, and both flavours share the outer window $17<R_{xy}\le60$~cm. In the following, we denote by \emph{low $R_{xy}$} the flavour-dependent union of the two inner windows and by \emph{high $R_{xy}$} the common outer one.
Within the considered mass range, the hidden vector mesons decay into a charged-lepton pair, either alone or together with a hidden pion: $V_D^0\to\ell^-\ell^+$ and $V_D^\pm\to\pi_D^\pm\ell^-\ell^+$ channels are analyzed separately. 
%We require the $V_D$ to decay inside the detector and apply the pair criteria of Table~\ref{tab:cuts}, where 
Note that the opening-angle requirement acts on electrons only. It removes the collinear $e^+e^-$ pairs from photon conversions, Dalitz decays, and split tracks, which are the dominant source of fake DVs with electrons and are absent for muons, so that no corresponding cut is needed in the muon channel.

The results for BP1--BP4 of long-lived $V^0_D$ and $V^{\pm}_D$ decays are shown in Tables~\ref{tab:two_body_yields} and~\ref{tab:three_body_yields}, respectively. Here, ${\rm Eff.}(\text{low }R_{xy})$ and
${\rm Eff.}(\text{high }R_{xy})$ are the selection efficiencies in the two regions after the full set of criteria. Both lepton channels are included and the efficiencies are weighted with the model branching fractions, ${\rm Eff.}={\rm BR}_e\,{\rm Eff.}(e^+e^-)+{\rm BR}_\mu\,{\rm Eff.}(\mu^+\mu^-)$, so that $N_{\text{event}} \;=\; \sigma\,\mathcal{L}\,{\rm Eff.}$, where $\sigma$ is the leading-order cross section of the chain $e^+e^-\to A'\gamma\to V_D\pi_D$, and $\mathcal{L}=1~\text{ab}^{-1}$ is considered here. 
%which we construct as
%\begin{equation}
%  \sigma \;=\; \sigma(e^+e^-\to A'\gamma)\;{\rm BR}(A'\to V_D\pi_D).
%\end{equation}
The production cross section is computed with MadGraph5\_aMC@NLO for $\sqrt{s}=10.58$~GeV with asymmetric beams of $4$~GeV $e^+$ and $7$~GeV $e^-$. 
%The generator gives $227.77$~fb for $m_{A'}=0.9$~GeV and $247.43$~fb for $m_{A'}=3.0$~GeV, both at $\epsilon=10^{-3}$; the latter is rescaled by the $\epsilon^2$ dependence to $2.4743$~fb for $\epsilon=10^{-4}$. No $K$ factor is included at this order. 
The branching fraction follows from the dark photon partial decay widths into a hidden pion pair and into a hidden pion plus a hidden vector meson, Eqs.~\eqref{eq:GammaApipipi} and~\eqref{eq:GammaApVpi} of Appendix~\ref{app:decays}, with $g$ fixed by the KSRF relation, Eq.~\eqref{eq:ksrf}. The cross sections quoted in Tables~\ref{tab:three_body_yields} and~\ref{tab:two_body_yields} are then obtained by multiplying these values by the branching fractions of $A'\to V_D^\pm\pi_D^\mp$ and $A'\to V_D^0\pi_D^0$, respectively, as given in Appendix~\ref{app:decays}.

\begin{table*}[htbp]
\centering
\caption{Signal event yields for the long-lived $V_D^0$ two-body decays at Belle~II for BP1–BP4 with $\mathcal{L}=1~\text{ab}^{-1}$. }
\begin{tabular}{|c|c|c|c|c|}
\hline
Benchmark Point & \(\sigma\) (fb) & Eff. (low \(R_{xy}\)) & Eff. (high \(R_{xy}\)) & \(N_{\text{event}}\) \\
\hline
BP1 & 42.48 & \(0.21\%\)           & \(0.816\%\)            & 435.8 \\
\hline
BP2 & 75.88 & \(0.013\%\)          & \(1.1\%\)              & 844.5 \\
\hline
BP3 & 0.461 & \(0.012\%\)           & \(5.7\%\)              & 26.4 \\
\hline
BP4 & 0.824 & \(0.006\%\)           & \(7.0\%\)             & 57.8 \\
\hline
\end{tabular}
\label{tab:two_body_yields}
\end{table*}

\begin{table*}[htbp]
\centering
\caption{Signal event yields for the long-lived $V_D^\pm$ three-body decays at Belle~II for BP1–BP4 with $\mathcal{L}=1~\text{ab}^{-1}$. }
\begin{tabular}{|c|c|c|c|c|}
\hline
Benchmark Point & \(\sigma\) (fb) & Eff. (low \(R_{xy}\)) & Eff. (high \(R_{xy}\)) & \(N_{\text{event}}\) \\
\hline
BP1  & 84.96 & \(0.013\%\)           & \(0.1035\%\)         & 99.0 \\
\hline
BP2  & 151.8 & \(0.008\%\)           & \(0.146\%\)           & 233.7 \\
\hline
BP3  & 0.923 & \(0.004\%\)          & \(4.5\%\)             & 41.6 \\
\hline
BP4  & 1.649 & \(0.0002\%\)          & \(4.5\%\)             & 74.2 \\
\hline
\end{tabular}
\label{tab:three_body_yields}
\end{table*}

The efficiencies in the two regions reflect the spatial distribution of the decay vertices: as
$m_{\pi_D}$ grows from $0.3$ to $1.0$~GeV and $\epsilon$ falls from $10^{-3}$ to $10^{-4}$, the flight distance of $V_D$ is extended, so that ${\rm Eff.}(\text{low }R_{xy})$ drops while
${\rm Eff.}(\text{high }R_{xy})$ increases. The same shift occurs between BP1 and BP2, and between BP3 and BP4, when $m_{\pi_D}/f_{\pi_D}$ increases from $3$ to $4\pi$ at fixed $m_{\pi_D}$ and $\epsilon$, where the hidden vector meson mass falls from $m_{V_D}/m_{\pi_D}=1.8$ to $1.6$. 

\begin{table}[htbp]

\centering
\begin{tabular}{|l|c|}  % 你要的 {|l|c|} 格式！
\hline
\textbf{Trigger} & \textbf{Conditions} \\
\hline
2 GeV energy 
& \parbox[t]{12cm}{%
The event requires at least one calorimeter cluster with energy $E_{\text{CMS}} > 2$ GeV, 
located within the polar angle range $22^\circ < \theta_{\text{lab}} < 139.3^\circ$.
} \\
\hline
Two tracks 
& \parbox[t]{12cm}{%
Two charged tracks are needed, both satisfying $38^\circ < \theta_{\text{lab}} < 127^\circ$ and $p_T > 300$ MeV, 
with an azimuthal opening angle $\Delta\phi > 90^\circ$ at the IP.
} \\
\hline
One muon 
& \parbox[t]{12cm}{%
A single reconstructed track is selected, with $38^\circ < \theta_{\text{lab}} < 127^\circ$ 
and transverse momentum $p_T > 900$ MeV.
} \\
\hline
1 GeV E sum 
& \parbox[t]{12cm}{%
The total energy of all calorimeter clusters ($E_{\text{lab}} > 100$ MeV, $27^\circ < \theta_{\text{lab}} < 128^\circ$) must exceed 1 GeV.
} \\
\hline
Displaced vertex 
& \parbox[t]{12cm}{%
At least one DV is required, with radial position $0.9\,\text{cm} < R < 60\,\text{cm}$, 
formed by two tracks each having $p_T > 100$ MeV and $38^\circ < \theta_{\text{lab}} < 127^\circ$.
} \\
\hline
\end{tabular}
\caption{Five trigger conditions considered in the analysis of Scenario~2, adapted from Refs~\cite{Bernreuther:2022jlj,Lu:2025cty}.}
\label{tab:trigger_conditions}
\end{table}

\begin{table}[htbp]
\centering
\begin{tabular}{|l|c|c|c|}
\hline
\textbf{Trigger Type} & $m_{A'} = 0.3$ GeV & $m_{A'} = 1$ GeV & $m_{A'} = 2.4$ GeV \\
\hline
2 GeV Energy & 16.98\% & 16.03\% & 19.48\% \\
After Cuts   & 0.37\%  & 0.06\%  & 0.27\%  \\
\hline
Two Tracks   & 39.51\% & 61.29\% & 71.23\% \\
After Cuts   & 4.72\%  & 1.54\%  & 12.74\% \\
\hline
One Muon     & 23.80\% & 28.17\% & 36.70\% \\
After Cuts   & 2.36\%  & 0.53\%  & 5.90\%  \\
\hline
1 GeV E sum  & 35.17\% & 36.39\% & 43.53\% \\
After Cuts   & 3.51\%  & 0.88\%  & 7.45\%  \\
\hline
Displaced Vertex & 43.24\% & 26.10\% & 30.79\% \\
After Cuts       & 8.40\%  & 1.88\%  & 10.31\% \\
\hline
\end{tabular}
\caption{Trigger and cut efficiencies for three dark photon masses. The first two columns coincide with BP1 and BP2; the third ($m_{A'}=2.4$~GeV, with the same $\epsilon=10^{-4}$ and $m_{\pi_D}/f_{\pi_D}=4\pi$ as BP3) is an additional scan point at which the two-vertex selection is still non-empty, whereas at $m_{A'}=3$~GeV (BP3) the dark shower yields fewer than two $V_D$ per event.}
\label{tab:trigger_efficiencies}
\end{table}

For the dark shower events of Scenario~II, the trigger is any of the five conditions of Table~\ref{tab:trigger_conditions}, and an event is selected if it contains at least two leading-$p_T$ long-lived $V_D$ satisfying
$0.2<R_{xy}<60$~cm, $-55\le z\le140$~cm and $17^\circ\le\theta_{\text{lab}}\le150^\circ$, with
daughters of $p_T>0.05$~GeV and the pair criteria of Table~\ref{tab:cuts}.  The two-vertex requirement suppresses punch-through pions, $R_{xy}>0.2$~cm rejects photon conversions, and material-interaction backgrounds are rejected for non-electron final states; at least one of the five triggers of Table~\ref{tab:trigger_conditions} must be satisfied.

Table~\ref{tab:trigger_efficiencies} summarizes the efficiencies of the five triggers, before and after the full event selections, for $m_{A'}=0.3$, $1$ and $2.4$~GeV.  The first two points coincide with BP1 and BP2; the third is an additional scan point with the parameters of BP3 ($\epsilon=10^{-4}$, $m_{\pi_D}/f_{\pi_D}=4\pi$), at which the dark shower still produces at least two $V_D$'s per event ($\langle N_{V_D}\rangle=1.36$, $c\tau_3=56$~mm), whereas at $m_{A'}=3$~GeV (BP3) the mean multiplicity drops to $0.8$ and no event survives the two-vertex selection.  Before selections, the two-track and one-muon triggers rise with $m_{A'}$ (two tracks from $39.51\%$ at $0.3$~GeV to $71.23\%$ at $2.4$~GeV, one muon from $23.80\%$ to $36.70\%$), because the harder decay products more easily satisfy the $p_T$ and $38^\circ<\theta_{\rm lab}<127^\circ$ requirements, and the 1~GeV $E_{\rm sum}$ trigger grows from $35.17\%$ to $43.53\%$, while the 2~GeV energy trigger stays between $16.03\%$ and $19.48\%$. The displaced-vertex trigger follows instead the lifetime of the $V_D$: it is the most efficient trigger for the intermediate BP1 ($43.24\%$), falls to $26.10\%$ for the long-lived BP2, most of whose $V_D$ leave the $0.9<R<60$~cm region before decaying, and is $30.79\%$ at $m_{A'}=2.4$~GeV, where $c\tau_3=56$~mm places most of the decay vertices inside the fiducial volume. After the full event selections, whose overall efficiencies are $8.86\%$, $1.97\%$ and $13.61\%$ at the three benchmarks, the displaced-vertex and two-track triggers remain the most efficient, retaining $8.40\%$ and $4.72\%$ ($m_{A'}=0.3$~GeV), $1.88\%$ and $1.54\%$ ($1$~GeV) and $10.31\%$ and $12.74\%$ ($2.4$~GeV) of \emph{all} simulated events, followed by the 1~GeV $E_{\rm sum}$ ($3.51\%$, $0.88\%$ and $7.45\%$) and one-muon ($2.36\%$, $0.53\%$ and $5.90\%$) triggers; the 2~GeV energy trigger is the weakest at all three benchmarks, never exceeding $0.37\%$.

\subsection{Mono-photon analysis}
\label{sec:monophoton}

We now describe the mono-photon analysis at Belle~II, whose objective is the expected sensitivity to events in which the only
detectable particle is the energetic photon, with an integrated luminosity of $50~\mathrm{ab}^{-1}$. This mono-photon signature commonly comes from the dark sector with stable particles and/or very long-lived particles. The baseline photon selection requires  $E_\gamma>2$~GeV and an energy-dependent polar angle window, optimized in two dark photon mass regimes following the prescription of Refs.~\cite{Duerr:2019dmv,Ko:2025drr}. For $m_{A'}<6.0$~GeV, the
photon polar angle must satisfy $\theta_{\text{min}}^{(1)}<\theta_{\gamma}<\theta_{\text{max}}^{(1)}$, where $\theta_{\text{min}}^{(1)}=a_1E_\gamma^2+b_1E_\gamma+c_1$ and
$\theta_{\text{max}}^{(1)}=a_2E_\gamma^2+b_2E_\gamma+c_2$, with $a_1=5.399^\circ/\mathrm{GeV}^2$,
$b_1=-58.82^\circ/\mathrm{GeV}$, $c_1=195.71^\circ$, $a_2=-7.982^\circ/\mathrm{GeV}^2$,
$b_2=87.77^\circ/\mathrm{GeV}$ and $c_2=-120.6^\circ$. For the high-mass regime ($m_{A'}\geq6.0$~GeV), the corresponding bounds $\theta_{\text{min}}^{(2)}=a_3E_\gamma^2+b_3E_\gamma+c_3$ and $\theta_{\text{max}}^{(2)}=a_4E_\gamma^2+b_4E_\gamma+c_4$ use $a_3=3.3133^\circ/\mathrm{GeV}^2$, $b_3=-33.58^\circ/\mathrm{GeV}$, $c_3=108.79^\circ$,
$a_4=-5.9133^\circ/\mathrm{GeV}^2$, $b_4=54.119^\circ/\mathrm{GeV}$ and $c_4=13.781^\circ$. These selections suppress beam-induced instrumental backgrounds and poorly reconstructed photons. 

The invisible configuration of the dark sector comprises three cases, and all of them are subject to the photon selection described above: (i) $A'\to\pi_D^+\pi_D^-$, (ii) $A'\to V_D^0\pi_D^0$, and (iii) $A'\to V_D^\pm\pi_D^\mp$. Here, the visible final state, a lepton pair, appears only if the hidden vector meson decays inside the detector. Consequently, an event is classified as invisible only when the $V_D$ exits the detector without decaying in any layer. 
In the analysis, this is implemented by rejecting every event whose reconstructed decay point falls inside the sensitive volume, i.e. inside any of the layers used for the veto. This requires the mean flight distance $\beta\gamma c\tau$ to exceed the distance to that surface along the trajectory, i.e. a sufficiently small kinetic mixing, since $c\tau\propto1/\epsilon^2$ at fixed masses. Cases (ii) and (iii) differ only in the visible topology that has to be vetoed, the two-body $V_D^0\to A'^*\to\ell^+\ell^-$ and the three-body $V_D^\pm\to\pi_D^\pm\ell^+\ell^-$ decays of Appendix~\ref{app:decays}. Specifically, electron pairs, muon pairs and hadronically decaying states from $V_D$ decays are rejected using criteria optimized independently for the two subsystems capable of detecting the charged secondaries: a CDC volume, $17^\circ<\theta_{\text{lab}}<150^\circ$, in which at least one of the two secondaries must carry more than $0.15$~GeV; and an outer KLM volume, $25^\circ<\theta_{\text{lab}}<145^\circ$, in which the two secondaries must carry more than $0.3$~GeV in total. Here, energies is used for electrons, while momentum is used for muons and hadronically decaying states. 

The expected number of signal events from the mono-photon signature is 
%then receives one contribution from each of the three cases,
\begin{equation}
\label{eq:Ns_mono}
  N_s \;=\; \sigma(e^+e^-\to A'\gamma)\times {\cal L}\times {\rm Eff.}\times 
  \Bigl[\,\mathrm{BR}(A'\to\pi_D^+\pi_D^-)
  \;+\;\mathrm{BR}(A'\to V_D\pi_D)\,\langle P_{\rm esc}\rangle\Bigr] ,
\end{equation}
with ${\cal L}=50~\mathrm{ab}^{-1}$, ${\rm Eff.}$ the efficiency of the photon selection, 
%i.e.\ the fraction of the produced $A'\gamma$ events that pass the energy and polar-angle criteria above, 
and $\langle P_{\rm esc}\rangle$ the probability that $V_D$ leaves the instrumented volume without decaying in any of the vetoed layers, averaged over the production kinematics. 
%The cross section is proportional to $\epsilon^2$ and the two branching fractions follow from the dark-photon partial decay widths of Ref.~\cite{Kuwahara:2023vfc}. 
In our analysis, the projected sensitivity follows from a background-free upper limit of three signal events at $95\%$ C.L..

\section{Long-lived particles in the proposed far detectors related to Belle II}
\label{sec:fardet}

\begin{table}[h!]
\caption{The geometric structure of GAZELLE and GODZILLA.}
\label{tab:detectors}
\centering
% lccccc → lcccc（5列）：Detector Name | Dimensions | Center (x,y,z) | Ω (sr) | Angular coverage
\begin{tabular*}{\linewidth}{@{\extracolsep{\fill}}lcccc@{}}
\hline
Detector Name       & Dimensions (m$^3$) & Center ($x,y,z$) (m) & $\Omega$ (sr) & Angular coverage \\ 
\hline
Baby-GAZELLE (BG)   & $4\times4\times4$  & $\approx10,-3.7,10$   & 0.12          & 0.95\%            \\
L-GAZELLE (LG)-B1   & $6\times16\times24$ & $\approx35,2.3,0$     & 0.34          & 2.7\%             \\
L-GAZELLE (LG)-B2   & $26\times16\times3$ & $\approx19,2.3,10.5$  & 0.76          & 6.0\%             \\
GODZILLA (GZ)       & $25\times10\times50$& $\approx-27,18,20$    & 0.74          & 5.9\%             \\ 
\hline
\end{tabular*}
\end{table}

The proposed GAZELLE detector comprises three far-forward configurations that differ in size, placement, and solid-angle coverage relative to the Belle~II IP: \textbf{Baby-GAZELLE (BG)}, a cube on the floor of the Tsukuba hall; \textbf{L-GAZELLE (LG)}, composed of the forward wall LG-B1 and the far wall LG-B2; and \textbf{GODZILLA (GZ)}, located outside the Tsukuba hall at ground level. Their dimensions, positions and solid-angle coverage are collected in Table~\ref{tab:detectors}~\cite{Dreyer:2021aqd,Lu:2025cty}. 

BG, given its small size and close placement, is suited to LLPs emitted at small angles and decaying close to the IP, with a narrow range and limited sensitivity. LG, with its balanced mid-field layout and the largest
solid-angle coverage, covers both near-end and far-end decays as well as wide-angle emission most
efficiently. GZ targets the far field, so that, although its coverage is broad, it has blind spots for near-field decays. The three detectors are
far-forward supplements to the Belle~II tracking volume, which already covers $90\%$ of the solid angle ($\Omega=11.5\,\text{sr}$)~\cite{Lu:2025cty}, and together with it form a near-middle-far
sequence~\cite{Dreyer:2021aqd,Lu:2025cty}.

In order to simulate the detection of long-lived hidden vector mesons in the proposed GAZELLE detector, we have applied the \textsc{Displaced Decay Counter} (\textsc{DDC})~\cite{Domingo:2023dew} which is a C++ numerical tool
that estimates the sensitivity to LLPs in far detectors from the output of Monte Carlo generators such as MadGraph5 and Pythia8~\cite{Berlin:2018tvf}. We implement a unified acceptance calculation for BG, GZ and LG with customized detector configurations inside \textsc{DDC}. BG is described by a single-layer cubic structure; GZ by five layers stratified along the beam axis; and LG by the single-layer LG-B1 and the four-layer LG-B2, five independent layers in total, which are used as the core analysis configuration in this work. Each detector is defined by cylindrical $(r,z)$ intervals, and every layer carries an angular weight given by its aperture $\Delta\phi/(2\pi)$, so that the acceptance respects the detector geometry.

For a target LLP, $V_D^0$ or $V_D^\pm$, the
single-particle acceptance $a_{\text{DCC}}$ is calculated by 
\textsc{DDC}~\cite{Domingo:2023dew}. The polar angle $\theta$ is extracted from the four-momentum and the Lorentz factor $\gamma$ and velocity $\beta$ from the mass and energy, giving the average laboratory flight distance before decay, $\beta\gamma c\tau_0$, with $\tau_0$ the proper lifetime. For every layer whose angular acceptance contains $\theta$, the decay probability inside its longitudinal interval is evaluated with
$P(\ell_1,\ell_2)=e^{-\ell_1/(\gamma v\tau_0)}-e^{-\ell_2/(\gamma v\tau_0)}$ and weighted by the layer aperture. The weighted sum over the layers gives $a_{\text{DCC}}$, and averaging over all produced particles gives the number of signal events, $N_s=\sigma\times\mathcal{L}\times a_{\text{DCC}}\times\text{BR}$, where $\text{BR}$ is the branching ratio of the LLP decaying to the visible final state under consideration. 

In dark shower samples, an event contains several long-lived states, so the single-particle acceptance has to be combined into event-level probabilities. For every event, we collect all long-lived hidden vector mesons, $V_D^0$ and $V_D^\pm$, counting each state only once, at its final appearance in the event record, so that particles appearing multiple times along the dark shower history are not double-counted.

For the $i$-th of the $N_{\rm LLP}$ long-lived states in an event, we compute the acceptance $a_{\text{DCC},i}\equiv a_{\text{DCC}}(\theta_i,\beta_i\gamma_i c\tau_0)$ using the procedure described above. Treating the decays as independent, the probability that none of them is reconstructed is
\begin{equation}
\label{eq:P0}
  P_0 \;=\; \prod_{i=1}^{N_{\rm LLP}}\left(1-a_{\text{DCC},i}\right) .
\end{equation}
The probability that exactly one state is reconstructed is the sum over the choices of that state,
\begin{equation}
\label{eq:P1}
  P_1 \;=\; \sum_{i=1}^{N_{\rm LLP}} a_{\text{DCC},i}\prod_{j\neq i}\left(1-a_{\text{DCC},j}\right) ,
\end{equation}
so that
\begin{equation}
\label{eq:Pge}
  P_{\ge1} \;=\; 1-P_0 , \qquad
  P_{\ge2} \;=\; 1-P_0-P_1 ,
\end{equation}
i.e.\ the Poisson-binomial form of independent trials with unequal probabilities. Averaging over all generated events, with events that contain no long-lived state entering with $P_{\ge1}=P_{\ge2}=0$, gives $\langle P_{\ge1}\rangle$ and $\langle P_{\ge2}\rangle$, and the corresponding yields are $N_s^{(\ge1,2)} \;=\; \langle P_{\ge1,2}\rangle\,\sigma\,\mathcal{L}\,\mathrm{BR}$, 
%\begin{equation}
%\label{eq:Ns_ge}
%  N_s^{(\ge1)} \;=\; \langle P_{\ge1}\rangle\,\sigma\,\mathcal{L}\,\mathrm{BR} ,
%  \qquad
%  N_s^{(\ge2)} \;=\; \langle P_{\ge2}\rangle\,\sigma\,\mathcal{L}\,\mathrm{BR} ,
%\end{equation}
which are the quantities entering the solid contours ($N_{\text{VD}}\ge1$) and dashed contours ($N_{\text{VD}}\ge2$) of Fig.~\ref{fig:twoadm}.

\section{Results}
\label{sec:results}

\begin{figure}[tbp] % 强制固定位置
    \centering
    \setlength{\tabcolsep}{0pt} % 彻底清零表格间距（核心：比3pt更小）
    
    \begin{subfigure}{0.44\textwidth} % 子图宽度适当放大，进一步填充空间
        \centering
        \includegraphics[width=\linewidth]{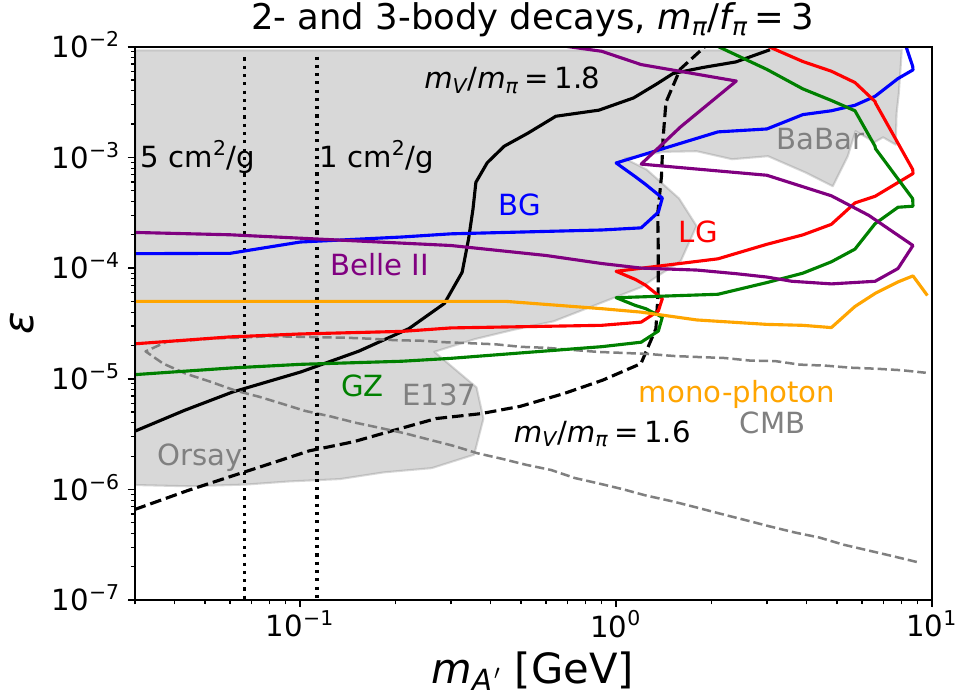}
    \end{subfigure}
    \hspace{1pt} % 子图间仅留2pt间隙（可改1pt/0pt，0pt则完全贴合）
    \begin{subfigure}{0.44\textwidth}
        \centering
        \includegraphics[width=\linewidth]{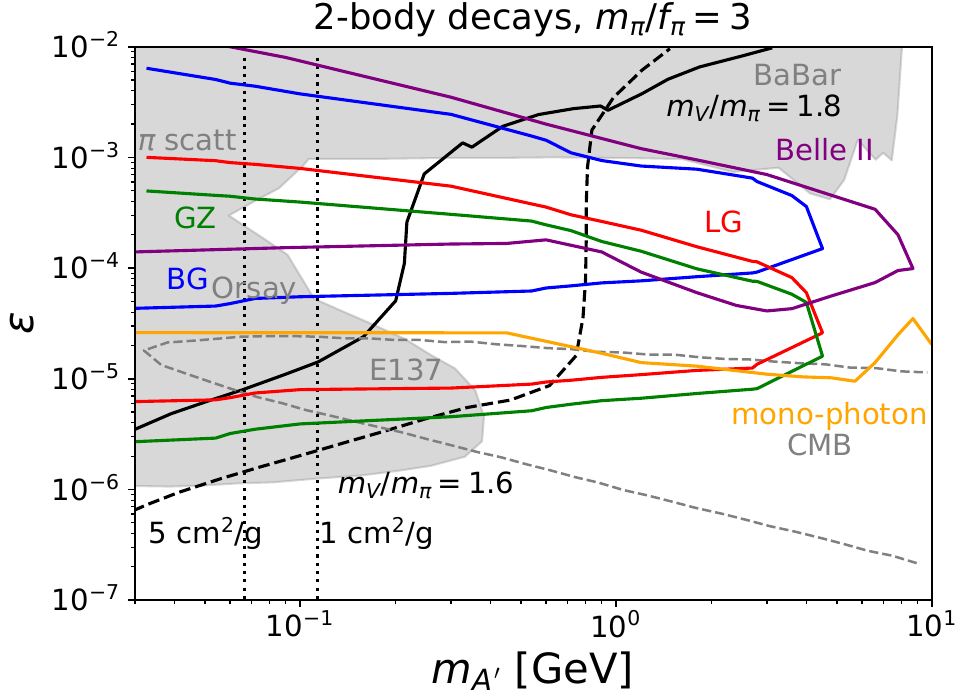}
    \end{subfigure}
    \vspace{0.3em} % 上下间隙也进一步减小（原0.5em→0.3em）}
    % 第二行：同上
    \begin{subfigure}{0.44\textwidth}
        \centering
        \includegraphics[width=\linewidth]{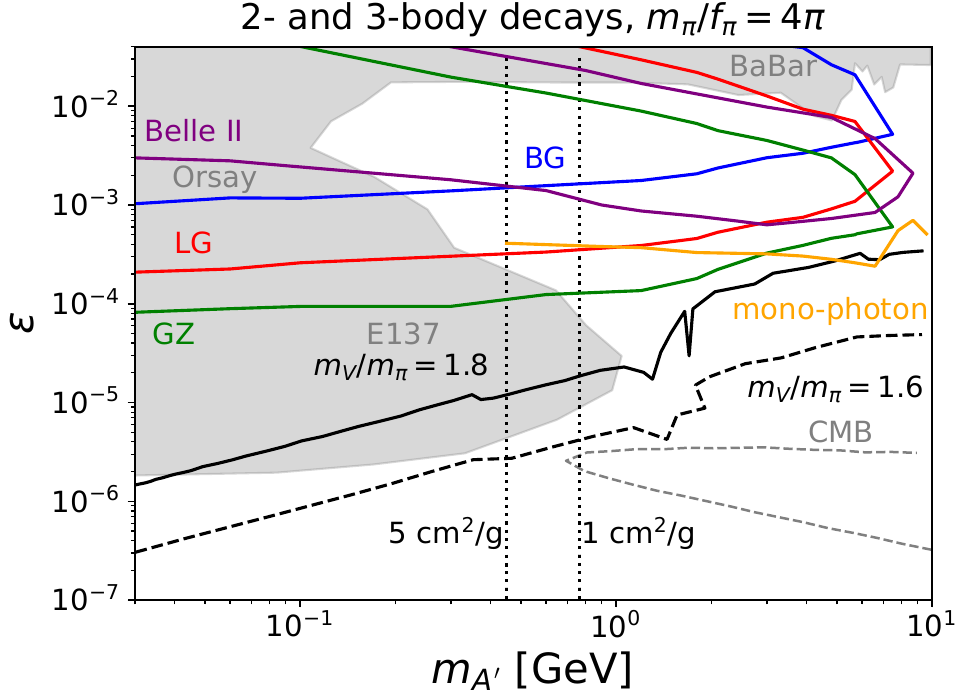 }
    \end{subfigure}
    \hspace{1pt}
    \begin{subfigure}{0.44\textwidth}
        \centering
        \includegraphics[width=\linewidth]{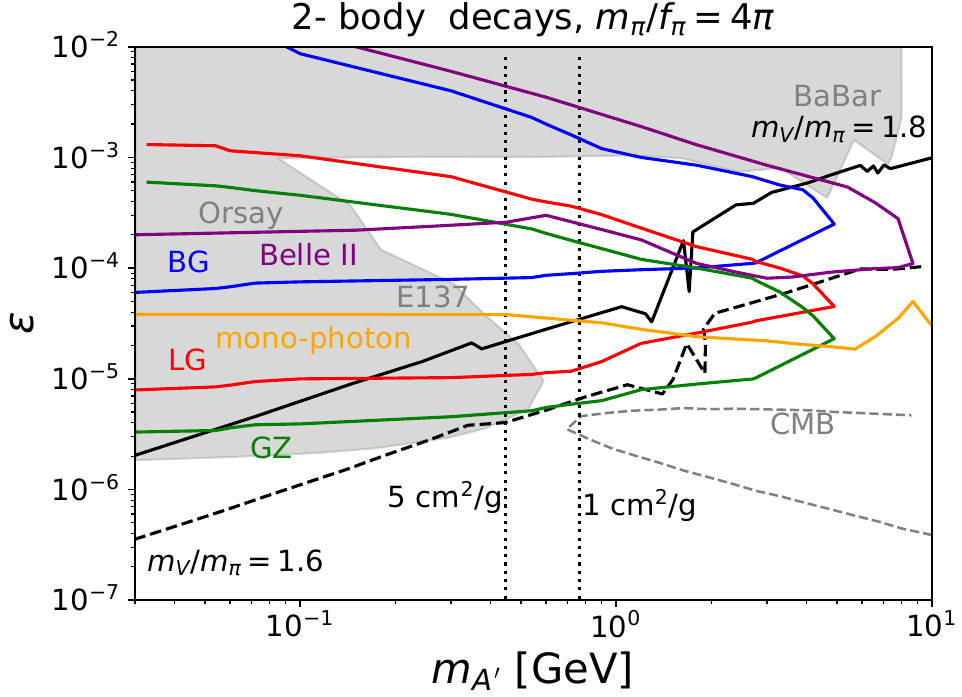}
    \end{subfigure}
    \caption{The future bounds from \(e^+e^-\to A'\gamma\to V_D^0\pi_D^0\gamma\) and \( V_D^{\pm}\pi_D^{\mp}\gamma\) processes with the integrated luminosity of \(50\ \text{ab}^{-1}\) in the hidden pion DM scenario: DV searches at Belle II (purple), LLP searches at L-GAZELLE (red), GZ (green), BG (blue) and the Belle II mono-photon (orange). The two vertical dotted lines mark the reference DM self-interaction cross sections, $5$ and $1$~cm$^2$/g. Here, parameters \(\alpha_D = 10^{-2}\), \(m_{A'}/m_\pi = 3\), and \(m_{V_D}/m_\pi = 1.8\) are fixed, with both 2-body and 3-body decays (left column) and pure 2-body decays (right column) considered, and 95\% C.L. contours which correspond to an upper limit of $N_s = 3$ with the assumption of background-free are applied. The Orsay~\cite{Davier:1989wz}, E137~\cite{Bjorken:1988as}, and BaBar~\cite{BaBar:2014zli} bounds are represented by the grey shaded regions in the lower-left, middle-left, and upper-right of each panel, respectively. The CMB bound is depicted by the grey dashed line at the bottom of each panel~\cite{Poulin:2016anj}. In each panel, hidden pions make up all of the DM along the solid (dashed) black contours for $m_V/m_\pi = 1.8~(1.6)$, while DM is overabundant below these lines~\cite{Berlin:2018tvf}.}
    \label{fig:ddc_overview}\end{figure}

Based on the search strategies in the above sections, the projected sensitivity to signals in Scenario~1 is shown in the $(m_{A'},\varepsilon)$ plane of Fig.~\ref{fig:ddc_overview}, for the two-body and three-body $V_D$ decays (left column) and the two-body-only $V_D$ decays (right column), with fixed $m_\pi/f_\pi=3$ (top) and $4\pi$ (bottom). Five colored contours give the expected reach of DV searches at Belle~II (purple), LLP searches at Baby-GAZELLE (BG, blue), L-GAZELLE (LG, red), GODZILLA (GZ, green) and the Belle~II mono-photon channel (orange). They are $95\%$ C.L. contours corresponding to three signal events in the background-free assumption, with the region above each contour being excluded. The grey shaded regions are excluded by Orsay~\cite{Davier:1989wz} in the lower-left corner, E137~\cite{Bjorken:1988as} in the middle-left part of the plane, and BaBar~\cite{BaBar:2014zli} above about $m_{A'}=1$~GeV. The grey dashed line along the bottom is the CMB bound, which follows from the energy injected by the late dark photon decays in the early Universe~\cite{Poulin:2016anj}, and the two vertical dotted lines labeled $5$ and $1$~cm$^2$/g bracket the reference values of the DM self-interaction cross section $\sigma_{\rm self}/m_{\pi_D}$ of Sec.~\ref{sec:scenI}. The solid and dashed black lines mark, for $m_V/m_\pi=1.8$ and $1.6$, the contours along which the hidden pions account for the whole DM abundance, below which the relic density is overabundant.

Because the signal cross section scales as $\epsilon^2$ while the flight distance of $V_D$ grows towards lower masses, the reach expands to smaller $\epsilon$ as $m_{A'}$ increases, until the shortening of the flight distance of $V_D$ and the falling vertexing efficiency above $m_{A'}\simeq 1$~GeV raise the lower boundary again. At $m_{A'}=1$~GeV, LLP searches at Baby-GAZELLE which is closest to the IP, reach the largest coupling, $\epsilon\simeq 2.2\times10^{-4}$, followed by DV searches at Belle~II ($\epsilon\simeq 1.1\times10^{-4}$) and by LLP searches at L-GAZELLE and GODZILLA ($\epsilon\simeq 3.1\times10^{-5}$ and $\epsilon\simeq 2.0\times10^{-5}$), which order the four detectors by the flight distance of $V_D$ they probe. All contours terminate around $m_{A'}\simeq3-4$~GeV, overlapping the mono-photon searches at Belle II, which reach at large $\epsilon$, and they are complementary to the grey regions, the far detectors extending beyond the Orsay region at the lowest masses and beyond the BaBar region at the highest ones they can probe, while the CMB line remains the strongest constraint at the smallest couplings. 

\begin{figure}[tbp]
\centering
% 第一张图
\begin{subfigure}{0.44\textwidth}
  \includegraphics[width=\linewidth]{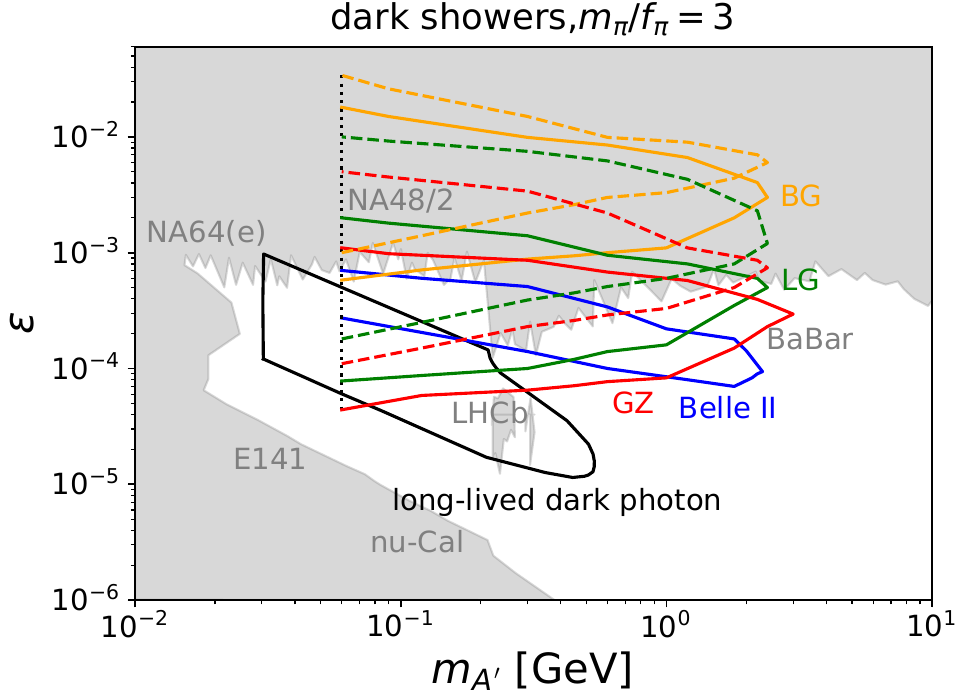}
  \label{fig:adm3}
\end{subfigure}
\hspace{1pt} 
% 第二张图
\begin{subfigure}{0.44\textwidth}
  \includegraphics[width=\linewidth]{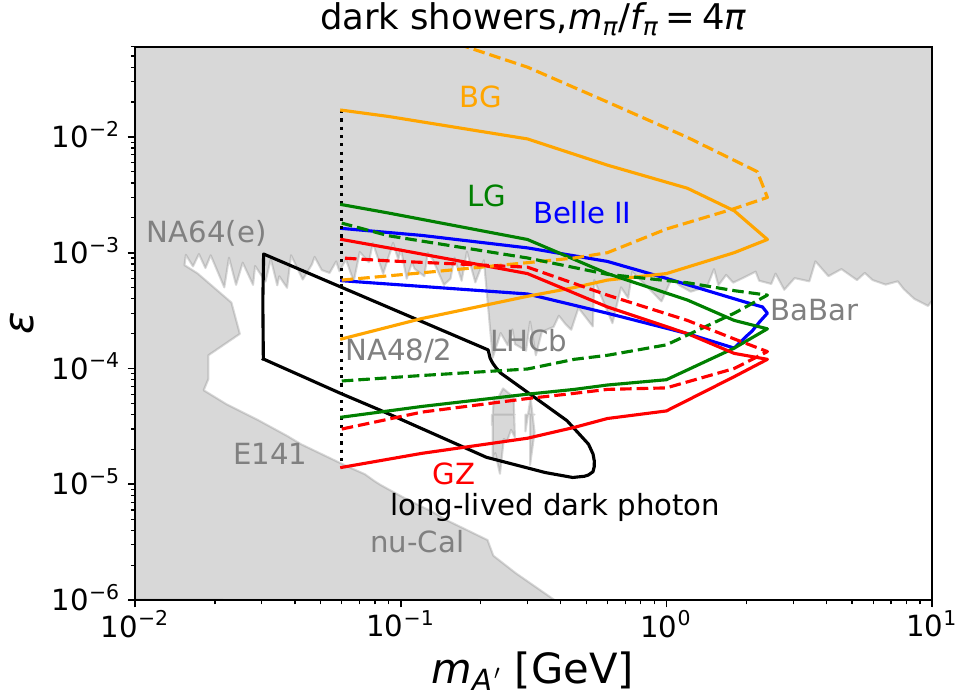}
  \label{fig:adm4pi}
\end{subfigure}
    \caption{The projected Belle II and future far detector sensitivity contours for the composite ADM scenario, considering the $e^+e^- \to A^{\prime\ast} \to q_D\bar{q}_D$ channel at Belle II with an integrated luminosity of 50 ab$^{-1}$. The curves correspond to different detector projections: Belle II (blue), L-GAZELLE (green), GZ (red), and BG (orange). In both panels, the solid contours correspond to events with detecting at least one long-lived $V_D$ in the final state ($N_{V_D} \ge 1$), while the dashed contours represent events containing two or more such LLPs ($N_{V_D} \ge 2$). The fixed model parameters are $\alpha_D = 10^{-2}$, $r_{\pi'} = m_{\pi'}/m_{A'} = 1.2$, and $r_V = m_V/m_{A'} = 2$, following the composite ADM mass spectrum $m_{A'} < m_{\pi'} \lesssim m_V$ with a dark sector charge matrix $Q = \frac{1}{3}\,\text{diag}(+2, -1, -1)$. Both panels assume background-free 95\% C.L. upper limits corresponding to $N_s = 3$. Existing experimental bounds from NA64(e)~\cite{NA64:2017vtt}, NA48/2~\cite{NA482:2015wmo}, LHCb~\cite{LHCb:2017trq}, E141~\cite{Riordan:1987aw}, Nu-Cal~\cite{Blumlein:2011mv,Blumlein:2013cua}, and BaBar~\cite{BaBar:2014zli} are shown as grey shaded regions, while the black contour encloses the parameter space by directly detecting the long-lived dark photon~\cite{Jaeckel:2023huy}.}
\label{fig:twoadm}
\end{figure}

Figure~\ref{fig:twoadm} shows the dark shower case in Scenario~2, $e^+e^-\to A'^{\ast}\to q_D\bar q_D\to$ dark hadrons with $\alpha_D=10^{-2}$, $r_{\pi'}=1.2$ and $r_V=2$ for $m_\pi/f_\pi=4\pi$ and $3$, every detector appearing twice, with detecting at least one (solid) or two (dashed) long-lived hidden vector mesons. The grey regions are excluded by NA64(e)~\cite{NA64:2017vtt}, NA48/2~\cite{NA482:2015wmo}, LHCb~\cite{LHCb:2017trq}, E141~\cite{Riordan:1987aw}, nu-Cal~\cite{Blumlein:2011mv,Blumlein:2013cua} and BaBar~\cite{BaBar:2014zli}, which cover, respectively, the low-mass region at the largest mixings, an intermediate-mass band, the range $m_{A'}\simeq0.5$--$1.5$~GeV, the low-mass region at moderate mixings, the smallest couplings at low mass and the region above $1$~GeV. 

The black contour in Fig.~\ref{fig:twoadm} is instead the boundary of the region in which a DV search of $A'$ is sensitive, taken from the $90\%$ C.L. contour of Ref.~\cite{Jaeckel:2023huy} for a mis-reconstruction length $\lambda=0.05$~cm and ${\cal L}=50~\mathrm{ab}^{-1}$ (Fig.~6 of that reference). It studies $e^+e^-\to\gamma A'$ with $A'\to\ell^+\ell^-$ in the vertex region $0.2~\mathrm{cm}<R<60~\mathrm{cm}$, treats the irreducible photon-conversion background together with a reducible prompt background described by an exponential mis-reconstruction profile and a flat mis-reconstruction probability of $10^{-6}$, counts events in mass bins with an opening-angle cut, and neglects the hadronic decays of the $A'$. The conversion background leaves only $0.2\lesssim R\lesssim0.9$~cm usable, with $0.2$--$0.6$~cm as the optimal window. The region is closed because the signal requires the $A'$ to decay \emph{inside} this volume: the event rate carries the decay-probability factor $e^{-r_{\min}/\lambda_X}-e^{-r_{\max}/\lambda_X}$, with $\lambda_X=\beta\gamma c\tau_{A'}$ and $r_{\min}=0.2$~cm, $r_{\max}=60$~cm, which vanishes both for $\lambda_X\ll r_{\min}$, where the $A'$ decays before reaching the vertex region, and for $\lambda_X\gg r_{\max}$, where it escapes beyond it. The sensitivity is therefore confined to an intermediate band of $\epsilon$ at each mass, and the contour closes. The contour is also bounded in $m_{A'}$, but at its two ends for different reasons. At the low-mass end it stops at $m_{A'}=30$~MeV, where they do not attempt to deal with the huge background issue. At the high-mass end, they neglect the $A'$ hadronic decays, which turn on at the pion threshold and dominate for $m_{A'}\gtrsim m_\pi$~\cite{ParticleDataGroup:2020ssz}, so the sensitivity above $m_{A'}\simeq m_\pi$ is reduced. The contour continues there, but with a smaller reach.

The reach of Fig.~\ref{fig:twoadm} is also limited at \emph{both} ends, so that the colored contours are closed. Here, the hidden quarks are produced directly via $e^+e^-\to q_D\bar q_D$ through an off-shell light $A'$. The mass $m_{A'}$, together with the ratios $r_\pi$ and $r_V$, determines the scale of hidden hadron masses. 
For larger $m_{A'}$, 
%these masses become a sizeable fraction of the available energy, 
the dark shower produces fewer long-lived hidden vector mesons and the contours terminate at $m_{A'}\simeq 1-3$~GeV. For smaller $m_{A'}$, they fall below the transverse-momentum cutoff point of the final-state radiation used in the Pythia8 simulation, $p_{T,\min}=0.1$~GeV, so that no dark shower develops and the reach stops at a minimum $m_{A'}$, marked by the two vertical dotted lines in each panel. The contours therefore terminate where they meet the existing bounds: in the $m_\pi/f_\pi=4\pi$ panel at $m_{A'}=0.3$~GeV, Baby-GAZELLE spans $\epsilon\simeq4.4\times10^{-4}-3.9\times10^{-2}$, Belle~II $\epsilon\simeq4.7\times10^{-4}-1.2\times10^{-3}$, L-GAZELLE $\epsilon\simeq6.5\times10^{-5}-1.4\times10^{-3}$ and GODZILLA $\epsilon\simeq2.8\times10^{-5}-7.8\times10^{-4}$, again ordered by distance from the IP. The requirement of two DVs is the most costly for Baby-GAZELLE and the mildest for Belle~II, whose two contours nearly coincide, and the $m_\pi/f_\pi=3$ panel gives the strongest exclusion, L-GAZELLE and GODZILLA reaching $\epsilon\simeq7.5\times10^{-3}$ and $\epsilon\simeq3.4\times10^{-3}$ at $m_{A'}=0.3$~GeV against $\epsilon\simeq1.4\times10^{-3}$ and $7.8\times10^{-4}$ for $4\pi$.

%\clearpage   % 先冲出图5/图6，避免落到文献表之后
\section{Conclusions}
\label{sec:concl}

We have studied the displaced-vertex and mono-photon signatures of a QCD-like hidden sector with a dark photon portal, at Belle~II and in the far detectors proposed for its forward region. The DM candidate is a hidden hadron, and the hidden vector mesons, \(V_D\), whose decay into hidden pions is kinematically closed, are long-lived over a wide range of kinetic mixing \(\epsilon\) and decay only through the dark photon portal, giving displaced di-lepton vertices and a mono-photon signatures. Their spectrum and decays follow from a chiral Lagrangian. Dedicated simulations and the detectability of such signals are the main focus of this work. 

Scenario~I, hidden-pion DM, has \(m_{A'}/m_{\pi_D}=3\). The on-shell decay \(A'\to V_D\pi_D\) yields one long-lived \(V_D\) per event, so a single displaced dilepton vertex can be produced. Its reach is limited only at high dark photon mass, ending at \(m_{A'}\simeq 3-4\)~GeV. Scenario~II is composite ADM with \(m_{\pi_D}/m_{A'}=1.2\). The novel dark shower signature from an off-shell $A'$ contains several long-lived \(V_D\) and stable \(\pi_D\), yielding events characterized by the number of displaced vertices, with the reach limited at both ends. The kinematic distributions underlying the selection are shown in Figs.~\ref{fig:kinematic_2body}
and~\ref{fig:kinematic_3body} for Scenario~I and in Figs.~\ref{fig:Vd_dist_BP123}
and~\ref{fig:Vd_distributions} for Scenario~II. The energies, angular separations, displacements, multiplicities, and flight distances encoded in these distributions distinguish the two topologies and separate the benchmarks. 

For Scenario~I, we identified two background-free regions of the vertex detector and optimized the displaced-vertex and mono-photon selections of Table~\ref{tab:cuts}. They give the benchmark yields collected in Tables~\ref{tab:three_body_yields} and~\ref{tab:two_body_yields}. The benchmark yields of these two tables, computed for $\mathcal{L}=1~\mathrm{ab^{-1}}$, are $26-845$ events.
%, well above $N_s=3$. {\color{red}These yields are quoted for the same background-free $95\%$ C.L. criterion that is used for the projections of Sec.~\ref{sec:results}, namely three signal events; adopting a more conservative (larger) upper limit on the signal rate, e.g.\ $N_s=5$, would shift the boundary in the kinetic mixing.} 
For Scenario~II, the dark shower events were instead passed through the five trigger conditions of
Table~\ref{tab:trigger_conditions} followed by the two-vertex selection of Sec.~\ref{sec:belle2}, and the
efficiencies obtained before and after the full event selections are collected in
Table~\ref{tab:trigger_efficiencies} for three benchmarks. After the selections, the displaced-vertex and two-track triggers remain the most efficient, while the 2~GeV energy trigger is the weakest at all three benchmarks. This study quantifies the response of the trigger menu to the multiplicity of the dark shower. 

The projections of these two scenarios are collected in Figs.~\ref{fig:ddc_overview} and~\ref{fig:twoadm}, both at $50~\mathrm{ab^{-1}}$ and for the same background-free $95\%$ C.L. criterion. The two figures show the same pattern: the region covered by each detector is fixed by the flight distance of $V_D$ that it can accept, which orders the four detectors in $\epsilon$. At $m_{A'}=1$~GeV, the search at Baby-GAZELLE reaches the largest mixing, $\epsilon\simeq2.2\times10^{-4}$, followed by the displaced-vertex search at Belle~II, $\epsilon\simeq1.1\times10^{-4}$, and by L-GAZELLE and GODZILLA, which only detect $V_D$ that survive out to their distance, $\epsilon\simeq3.1\times10^{-5}$ and $2.0\times10^{-5}$. The four detectors therefore cover a continuous range of hidden vector meson lifetimes, and their contours extend beyond the Orsay, E137 and BaBar limits towards the CMB bound, overlapping the region in which the hidden sector reproduces the observed DM abundance. Both the three-body $V^{\pm}_D$ decay channel and the smaller value of $m_{\pi_D}/f_{\pi_D}$ enlarge these regions, as can be seen by comparing the two columns and the two rows of Fig.~\ref{fig:ddc_overview}: the panels with $m_{\pi_D}/f_{\pi_D}=3$ extend to the smallest mixing values. In Scenario~II, the dark shower produces several $V_D$ per event, so we additionally draw the exclusion regions separately for events with at least one and at least two displaced vertices detected. 

In summary, this work delivers a topology-resolved feasibility study of a QCD-like hidden sector at Belle~II and its far detectors. Combining with dedicated trigger requirements and event selections, we show that displaced di-lepton vertices and mono-photon signatures can be observed background-free with yields above discovery threshold. The two scenarios provide complementary probes, single displaced vertices from the on-shell portal and multi-vertex events from the dark shower, while Belle~II and the far detectors cover a continuous range of \(V_D\) lifetimes, extend the kinetic-mixing reach towards the CMB bound and the DM abundance region, and quantify the trigger response to dark shower multiplicity. These results establish a powerful, complementary search strategy and concrete benchmarks for long-lived hidden vector mesons. 

%{\color{blue}The purpose of this work was to establish the long-lived dark vector meson as a search channel for QCD-like hidden sectors at Belle~II and in the far detectors proposed for its forward region, and to provide the corresponding projections in the two benchmark scenarios. The two sets of results are presented in the $(m_{A'},\epsilon)$ plane. In the hidden-pion scenario the reach follows from the on-shell $A'\to V_D\pi_D$ production, which yields one $V_D$ and hence one displaced di-lepton vertex per event, and it excludes mixings down to $\epsilon\simeq1.1\times10^{-4}$ at Belle~II and $\epsilon\simeq2\times10^{-5}$--$2\times10^{-4}$ at GAZELLE for $m_{A'}=1$~GeV. In the composite ADM scenario the dark shower produces several long-lived $V_D$ per event, so that the multiplicity of the displaced vertices becomes the observable, and the reach is closed at both ends, $\epsilon\simeq4.7\times10^{-4}$--$1.2\times10^{-3}$ at Belle~II and $\epsilon\simeq3\times10^{-5}$--$4\times10^{-2}$ at GAZELLE for $m_{A'}=0.3$~GeV. In summary, these projections show that the displaced di-lepton vertices of long-lived dark vector mesons probe a large part of the parameter space in which QCD-like hidden sectors account for the observed DM abundance, and that the Belle~II programme, together with the far detectors proposed for its forward region, is able to test it.}
%%%%%%%%%%%%%%%%%%%%%%%%%%%%%%%%%%%%%%%%%%%%%
\section*{Acknowledgments}
%%%%%%%%%%%%%%%%%%%%%%%%%%%%%%%%%%%%%%%%%%%%%
C.T.L. and W.B.H. are supported by the National Natural Science Foundation of China (NNSFC) under grants No.~12335005, No.~12575118, and the Special funds for postdoctoral overseas recruitment, Ministry of Education of China. 

\begin{appendix}
\section{Two-body and three-body decay widths of the hidden vector mesons}
\label{app:decays}

The decay width formulas of hidden vector mesons used in the phenomenological studies are collected here. For hidden vector mesons in strongly interacting hidden sectors, two classes of channels dominate: the two-body decay of $V^0_D$ into SM lepton pairs, and the three-body decay of $V^{\pm}_D$ into a $\pi^{\pm}_D$ plus a SM lepton pair~\cite{Kuwahara:2023vfc}.

The $V^0_D$ couples to the SM through the $V_D^0$--$A'$--photon mixing chain.  The two-body
decay rate is
\begin{equation}
\label{eq:Vll}
  \Gamma(V_D^0\to \ell^+\ell^-) \;=\;
  \frac{16\pi\,\alpha_D\,\alpha\,\epsilon^2}{3\,g^2}\,
  \bigl[\mathrm{Tr}(Q\,T)\bigr]^2\,
  \frac{m_{V_D}^2}{\left(m_{A'}^2-m_{V_D}^2\right)^2}\,
  m_{V_D}\,
  \sqrt{1-\frac{4m_\ell^2}{m_{V_D}^2}}\,
  \left(1+\frac{2m_\ell^2}{m_{V_D}^2}\right) ,
\end{equation}
where $Q$ is the dark quark charge matrix and $T$ the relevant $SU(3)_D$ generator for the decaying
vector state (the trace convention is that of Eq.~\eqref{eq:sigma}).  Note that Eq.~\eqref{eq:Vll} is
regular for the entire benchmark parameter space because the hierarchy $m_{A'}\neq m_{V_D}$ holds
strictly. The $V^0_D$ decaying to the SM hadronic mode follows from the $R$-ratio,
\begin{equation}
\label{eq:R1}
  \Gamma(V_D^0\to \mathrm{SM\ hadrons}) \;=\;
  R\!\left(\sqrt s = m_{V_D}\right)
  \Gamma(V_D^0\to \mu^+\mu^-) ,
\end{equation}
with $R(\sqrt s)\equiv \sigma(e^+e^-\to \mathrm{hadrons})/
\sigma(e^+e^-\to\mu^+\mu^-)$ the experimental hadronic $R$-ratio~\cite{ParticleDataGroup:2020ssz}.

The $V^{\pm}_D$ decays through the three-body channel $V_D^\pm\to \pi_D^\pm\,\ell^+\ell^-$ via an
off-shell dark photon. In the rest frame of the initial hidden vector meson, the invariant mass squared $m_{\ast}^2$ of the off-shell $A'$ spans $4m_\ell^2\le m_{\ast}^2\le (m_{V_D}-m_{\pi_D})^2$, and the differential rate factorizes as
\begin{equation}
\label{eq:dGamma}
  \frac{d\Gamma(V^{\pm}_D\to \pi^{\pm}_D\ell^+\ell^-)}{dm_{\ast}^2} \;=\;
  \Gamma_{V^{\pm}_D\to \pi^{\pm}_D A'^{\ast}}(m_{\ast})\;\times\;
  \frac{1}{\pi}\,
  \frac{m_{\ast}\,\Gamma_{A'^{\ast}\to \ell^+\ell^-}(m_*)}
       {\left(m_{\ast}^2-m_{A'}^2\right)^2
        +\left(m_{A'}\Gamma_{A'}^{\rm tot}\right)^2} ,
\end{equation}
where $\Gamma_{A'}^{\rm tot}$ is the total dark photon width. Here, the narrow
width approximation applies for $\epsilon\lesssim10^{-3}$; otherwise the
propagator in Eq.~\eqref{eq:dGamma} is used directly. The partial
two-body decay rate entering Eq.~\eqref{eq:dGamma} is
\begin{equation}
\label{eq:VpiA}
  \Gamma_{V^{\pm}_D\to \pi^{\pm}_D A'}(m_{A'}) \;=\;
  \frac{3\,g^2\,\alpha_D}{128\,\pi^4\, f_{\pi_D}^2}\,
  \left[\mathrm{Tr}\!\left(\{Q,T\}T\right)\right]^2\,
  \frac{1}{m_{V_D}^3}\,
  \lambda^{3/2}\!\left(m_{V_D}^2,\,m_{\pi_D}^2,\,m_{A'}^2\right) ,
\end{equation}
with $\lambda(x,y,z)=x^2+y^2+z^2-2xy-2xz-2yz$ the K\"all\'en
function. The form of off-shell dark photon decay width to SM states is 
\begin{equation}
\label{eq:Asll}
  \Gamma_{A'^{\ast}\to \ell^+\ell^-}(m_{A'}=m_{\ast}) \;=\;
  \frac{\epsilon^2\,\alpha}{3}\, m_{\ast}\,
  \left(1+\frac{2m_\ell^2}{m_{\ast}^2}\right)
  \sqrt{1-\frac{4m_\ell^2}{m_{\ast}^2}} ,
\end{equation}
and, analogously to Eq.~\eqref{eq:R1}, decaying to hadrons with
$\Gamma_{A'\to\rm had}(m_{\ast})=R(m_{\ast})\,\Gamma_{A'\to\mu^+\mu^-}(m_{\ast})$.

The decomposition behind Eq.~\eqref{eq:dGamma} is made at the intermediate dark photon,
$V_D^\pm\to\pi_D^\pm+A'^{\ast}(q)$ followed by $A'^{\ast}(q)\to\ell^+\ell^-$ (or hadrons), where
$q=p_3+p_4$ is the four-momentum carried by the off-shell $A'$ and $p_{3,4}$ are those of the
lepton pair.  Inserting unity in the three-body phase space in the form
\begin{equation}
\label{eq:unity}
\begin{split}
1 \;&=\;\int\!\frac{dm_{\ast}^2}{2\pi}\int\!\frac{d^4q}{(2\pi)^4}\,
      (2\pi)^4\delta^{(4)}(q-p_3-p_4)\,
      \theta(q^0)\,2\pi\delta(m_{\ast}^2-q^2)\\[2pt]
   &=\;\int\!\frac{dm_{\ast}^2}{2\pi}\int\!\frac{d^3q}{(2\pi)^3\,2E_q}\,
      (2\pi)^4\delta^{(4)}(q-p_3-p_4)\, ,
\end{split}
\end{equation}
with $E_q^2=m_{\ast}^2+|\vec q|^2$, splits the rate into the two-body production of the off-shell dark photon and its subsequent decay, and reduces the three-body decay width to a one-dimensional integral over the virtuality $m_{\ast}^2$, so that
\begin{equation}
\label{eq:Gamma3body}
\begin{split}
  \Gamma(V_D^\pm\to\pi_D^\pm\,\ell^+\ell^-)
  \;=\;&\int_{4m_\ell^2}^{(m_{V_D}-m_{\pi_D})^2}\!dm_{\ast}^2\;
  \frac{1}{\pi}\,
  \Gamma_{V_D\to\pi_D A'^{\ast}}(m_{\ast})\\
  &\times\;
  \frac{m_{\ast}\,\Gamma_{A'^{\ast}\to\ell^+\ell^-}(m_{\ast})}
       {\left(m_{\ast}^2-m_{A'}^2\right)^2+\left(m_{A'}\Gamma_{A'}^{\rm tot}\right)^2}\, ,
\end{split}
\end{equation}
whose integrand is Eq.~\eqref{eq:dGamma}. It is this integral form that allows the hadronic final states to be incorporated: defining
$\Gamma_{A'^{\ast}\to{\rm SM}}(m_{\ast})=\Gamma_{A'^{\ast}\to\ell^+\ell^-}(m_{\ast})+\Gamma_{A'^{\ast}\to{\rm had}}(m_{\ast})$
with $\Gamma_{A'^{\ast}\to{\rm had}}(m_{\ast})=R(m_{\ast})\,\Gamma_{A'^{\ast}\to\mu^+\mu^-}(m_{\ast})$ as in
Eq.~\eqref{eq:R1}, one replaces $\Gamma_{A'^{\ast}\to\ell^+\ell^-}$ by
$\Gamma_{A'^{\ast}\to{\rm SM}}$ in Eq.~\eqref{eq:Gamma3body} and sums over the lepton flavours. 
Finally, because the spectral function of Eq.~\eqref{eq:Gamma3body} is normalized as
\begin{equation}
\label{eq:specnorm}
  \int dm_{\ast}^2\;\frac{1}{\pi}\,
  \frac{m_{\ast}\,\Gamma_{A'}^{\rm tot}}
       {\left(m_{\ast}^2-m_{A'}^2\right)^2+\left(m_{A'}\Gamma_{A'}^{\rm tot}\right)^2}
  \;=\;1 ,
\end{equation}
Eq.~\eqref{eq:Gamma3body} reduces to Eq.~\eqref{eq:VpiA} evaluated at $m_{A'}$ in the
narrow-width limit stated after Eq.~\eqref{eq:dGamma}.

The branching ratios of a visible dark photon depend on $m_{A'}$ through the SM thresholds: below
$2m_\mu\simeq0.21$~GeV only $A'\to e^+e^-$ is open and $\mathrm{BR}\simeq 100\%$; between $0.21$~GeV and
the two-pion threshold $2m_{\pi^\pm}\simeq0.28$~GeV, the $e^+e^-$ and $\mu^+\mu^-$ modes each carry
approximately $50\%$ (up to $O(m_\ell^2/m_{A'}^2)$ corrections); above $2m_{\pi^\pm}$ hadronic final
states open, and for $0.3\lesssim m_{A'}/{\rm GeV}\lesssim1.8$, the $\pi^+\pi^-$ and multi-hadron modes
dominate wherever the measured $R$-ratio is $\gtrsim 2$, while the leptonic modes remain at the level
$\mathrm{BR}_{\ell\ell}\simeq 1/(R+2)$. In particular, for $m_{A'}\gtrsim1.8$~GeV (where
$R\simeq2$--$2.6$ experimentally), the hadronic branching ratio is about $50$--$60\%$ and \textit{each}
leptonic mode carries $\sim 20$--$25\%$.

%The proper lifetime follows from the total width, $c\tau_{V_D}=\hbar/\Gamma_{V_D}^{\rm tot}$ (natural units: $c\tau=1/\Gamma$).

The branching fractions of dark photon into dark channels used in Sec.~\ref{sec:belle2} follow from its partial decay widths~\cite{Kuwahara:2023vfc}
\begin{align}
  \Gamma(A'\to\pi_D^+\pi_D^-) &= \frac{2\alpha_D m_{A'}}{3\pi}\Bigl(1-\frac{4m_{\pi_D}^2}{m_{A'}^2}\Bigr)^{3/2}\Bigl(1-\frac{m_{A'}^2}{m_{V_D}^2}\Bigr)^{-2}, \label{eq:GammaApipipi}\\
  \Gamma(A'\to V_D\pi_D) &= \frac{3g^2\alpha_D}{128\pi^4 f_{\pi_D}^2}\,\frac{\lambda^{3/2}(m_{A'}^2,m_{V_D}^2,m_{\pi_D}^2)}{m_{A'}^3}, \label{eq:GammaApVpi}
\end{align}
with $g$ fixed by the KSRF relation, Eq.~\eqref{eq:ksrf}. The three charge states $V_D^0\pi_D^0$, $V_D^+\pi_D^-$ and $V_D^-\pi_D^+$ are counted equally, so that $\Gamma(A'\to V_D\pi_D)=3\,\Gamma_{V\pi}$, where $\Gamma_{V\pi}$ is the single-channel width of Eq.~\eqref{eq:GammaApVpi}; hence
\begin{equation}
  {\rm BR}(A'\to V_D\pi_D)=\frac{3\Gamma_{V\pi}}{\Gamma_{\pi\pi}+3\Gamma_{V\pi}},
\end{equation}
which is $55.9\%$ for $m_{\pi_D}/f_{\pi_D}=3$ and $99.9\%$ for $4\pi$; one third of it belongs to the two-body channel share $V_D^0\pi_D^0$ and two thirds to the three-body channel share $V_D^\pm\pi_D^\mp$. 
\end{appendix}

% =====================================================================
% refs_paper_merged_bibitems.tex
% MERGED reference list for the manuscript.
%
% Entries 1-27  = the author's existing reference list, verbatim and in the
%                 same order, so nothing already numbered in chapters
%                 I/III/IV shifts.
% Entries 28-62 = the 35 genuinely NEW Chapter II references, in order of
%                 first citation in chapter II.
% Format = INSPIRE LaTeX (US) (keys = INSPIRE keys).
%
% DEDUPLICATED: Kuwahara:2023vfc, Fabbrichesi:2020wbt, Berlin:2018tvf and
% Poulin:2016anj were already in the author's list (there: [14], [18],
% [16], [10]) and are NOT duplicated here.
%
% NUMBERING: a manual thebibliography numbers by LIST POSITION, so the
% printed numbers follow this order.  For strict first-citation numbering
% across the whole paper, either reorder once chapters I/III/IV carry
% \cite keys, or switch to BibTeX (\bibliography) where natbib numbers by
% citation order automatically.
% =====================================================================

\end{document}